\documentclass[pra,onecolumn,groupedaddress,superscriptaddress,amsmath,amssymb,a4paper]{revtex4}
\usepackage[T1]{fontenc}
\usepackage{mathtools,amsthm,mathrsfs,bm}
\usepackage{graphicx}
\usepackage{xcolor}
\usepackage{hyperref}
\usepackage{tikz}
\usepackage{caption}
\usepackage{subcaption}
\usepackage{enumerate}
\usepackage{array,makecell}

\colorlet{colA}{black!20!green!75}
\colorlet{colB}{blue!45}          
\colorlet{colOne}{black!70}       
\colorlet{colGrid}{gray!85}       
\colorlet{colFine}{gray!7}       
\newcommand{\finewidth}{0.2pt}

\newcommand{\matsize}{3.2}

\newcommand{\cellij}[5]{ 
  \pgfmathtruncatemacro{\rr}{(#1-1)*\matd+#2}
  \pgfmathtruncatemacro{\cc}{(#3-1)*\matd+#4}
  \fill[#5] (\cc-0.5,-\rr+0.5) circle (0.4);
}

\newcommand{\Choi}[3]{
  \def\matd{#2}
  \pgfmathtruncatemacro{\matN}{#2*#2}
  \pgfmathtruncatemacro{\dm}{\matd-1}
  \pgfmathsetmacro{\sc}{\matsize/\matN}
  \begin{tikzpicture}[scale=\sc]
    \foreach \i in {1,...,\matd}{
      \foreach \j in {1,...,\matd}{
        \ifnum\i=\j
          \cellij{\i}{\j}{\i}{\j}{colA}
        \else
          \cellij{\i}{\j}{\i}{\j}{colB}
        \fi
      }
    }
    \ifcase #1 \or
      \foreach \i in {2,...,\dm}{
        \cellij{\i}{1}{1}{\i}{colOne}
        \cellij{1}{\i}{\i}{1}{colOne}
      }
      \cellij{1}{1}{\matd}{\matd}{colOne}
      \cellij{\matd}{\matd}{1}{1}{colOne}
    \or
      \foreach \i in {2,...,\matd}{
        \cellij{1}{1}{\i}{\i}{colOne}
        \cellij{\i}{\i}{1}{1}{colOne}
      }
    \or
      \pgfmathtruncatemacro{\mm}{\matd-#3}%
      \pgfmathtruncatemacro{\mmp}{\matd-#3+1}%
      \foreach \i in {2,...,\mm}{
        \cellij{\i}{1}{1}{\i}{colOne}
        \cellij{1}{\i}{\i}{1}{colOne}
      }
      \foreach \i in {\mmp,...,\matd}{
        \cellij{1}{1}{\i}{\i}{colOne}
        \cellij{\i}{\i}{1}{1}{colOne}
      }
    \fi
    \foreach \k in {0,\matd,...,\matN}{
      \draw[colGrid, thin] (\k,0) -- (\k,-\matN);
      \draw[colGrid, thin] (0,-\k) -- (\matN,-\k);
    }
    \foreach \k in {0,1,...,\matN}{
      \draw[colFine, line width=\finewidth] (\k,0) -- (\k,-\matN);
      \draw[colFine, line width=\finewidth] (0,-\k) -- (\matN,-\k);
    }
  \end{tikzpicture}
}

\newtheorem{proposition}{Proposition}  

\newtheorem{lemma}{Lemma}
\newtheorem{theorem}{Theorem}  
\theoremstyle{definition}
\newtheorem{definition}{Definition}  

\newtheorem{remark}{Remark}

\newcommand{\bra}[1]{\langle #1|}
\newcommand{\ket}[1]{|#1\rangle}

\DeclareMathOperator{\Tr}{Tr}

\DeclareMathOperator{\Ran}{Ran}
\DeclareMathOperator{\spanop}{span}
\DeclareMathOperator{\rank}{rank}

\usepackage{orcidlink}

\begin{document}

\title{Sparse positive maps on qudits: higher positivity, exact decomposability boundaries, and PPT edge states}

\author{Davide Poderini\,\orcidlink{0000-0003-0577-1608}}
	\email[Davide Poderini: ]{davide.poderini@unipv.it}
	\affiliation{Dipartimento di Fisica, Università degli Studi di Pavia, Via Agostino Bassi 6, 27100, Pavia, Italy}

\author{Fabio Benatti\,\orcidlink{0000-0002-0712-2057}}
	\email[Fabio Benatti: ]{fbenatti@units.it}
	\affiliation{Dipartimento di Fisica, Università di Trieste, Strada Costiera 11, 34151 Trieste, Italy}
	\affiliation{INFN Sezione di Trieste, Via Alfonso Valerio 2, 34151, Trieste, Italy}

\author{Chiara Macchiavello\,\orcidlink{0000-0002-2955-8759}}
	\email[Chiara Macchiavello: ]{chiara.macchiavello@unipv.it}
	\affiliation{Dipartimento di Fisica, Università degli Studi di Pavia, Via Agostino Bassi 6, 27100, Pavia, Italy}
	\affiliation{INFN Sezione di Pavia, Via Agostino Bassi 6, 27100, Pavia, Italy}

\author{Massimiliano F. Sacchi\,\orcidlink{0000-0002-8909-2196}}
	\email[Massimiliano F. Sacchi: ]{massimiliano.sacchi@unipv.it}
	\affiliation{CNR-Istituto di Fotonica e Nanotecnologie, Piazza Leonardo da Vinci 32, 20133, Milano, Italy}
	\affiliation{Dipartimento di Fisica, Università degli Studi di
          Pavia, Via Agostino Bassi 6, 27100, Pavia, Italy}

\begin{abstract}
Positive but not completely positive maps provide a dual description of
bipartite entanglement, while indecomposable and atomic maps detect,
respectively, PPT entanglement and its low-Schmidt-number sector.  We study two
two-parameter families of maps on $M_d$, denoted by $\Phi_{a,b}^{(d)}$ and
$\widetilde\Phi_{a,b}^{(d)}$, together with interpolating maps
$\Phi_{a,b}^{(d,r)}$.  Although the two principal families have different
sparse coupling patterns, they share the same positivity region.  Their
higher-order behavior is nevertheless sharply different.  The star-shaped
maps $\widetilde\Phi_{a,b}^{(d)}$ exhibit a genuine hierarchy of
$k$-positivity cones and are decomposable throughout their positivity region.
For the Choi-type maps $\Phi_{a,b}^{(d)}$, every level of positivity above
ordinary positivity collapses to complete positivity, whereas the positivity
region contains a nontrivial indecomposable sector.  We determine its exact
boundary in every dimension.  For $d=3$ the nontrivial boundary is linear; for
$d\ge4$ it consists of a universal linear branch followed by a
dimension-dependent branch governed by a cubic equation.  Two complementary
PPT constructions detect the entire indecomposable region: embedded qutrit
edge states on the linear branch and a full-dimensional two-parameter family
of PPT edge states on the nonlinear branch.  The detecting states and their
partial transposes have Schmidt number two, so atomicity and
indecomposability coincide within the family $\Phi_{a,b}^{(d)}$.  In the
qutrit case these PPT states generate extremal and exposed rays of the PPT
cone; for $d\ge4$ they remain edge states but are not extremal.  Finally, we
derive the exact decomposability boundary for $\Phi_{a,b}^{(d,r)}$ and identify
a symmetry under exchange of the numbers of Choi-type and star-shaped legs.
These families therefore provide an analytically solvable framework in which
positivity, higher positivity, decomposability, atomicity, Schmidt number, and
PPT-state geometry can be compared in arbitrary dimension.
\end{abstract}

\maketitle

\tableofcontents

\section{Introduction and map families}
\label{sec:intro}
Positive linear maps provide one of the most direct formulations of the
bipartite separability problem.  A state is separable if and only if it remains
positive under $\operatorname{id}\otimes\Phi$ for every positive map $\Phi$;
through the Choi--Jamio\l{}kowski correspondence, this criterion is equivalent
to the duality between separable states and block-positive operators
\cite{Jamiolkowski1972,Choi1972,Choi1975,Horodecki1996}.  Completely positive
maps describe quantum operations, whereas positive maps that are not
completely positive define entanglement witnesses.  Indecomposable positive
maps are especially important because they can detect PPT entangled states,
which are invisible to decomposable maps
\cite{Peres1996,Horodecki1996,Woronowicz1976,Lewenstein2000}.

Analytically tractable families are useful because ordinary positivity,
$k$-positivity, complete positivity, decomposability, atomicity, and Schmidt
number are governed by different convex cones and generally require different
methods.  Sparse Choi structures can make these questions exactly solvable
without suppressing the phenomena of interest: block positivity reduces to a
product-vector minimization, complete positivity to small spectral blocks, and
decomposability to an explicit $P+Q^\Gamma$ construction that can be matched to
PPT test states.  The resulting framework connects the Choi map and its
generalizations with the geometry of indecomposable witnesses, PPT edge
states, and exposed faces
\cite{ChoKyeLee1992,HaKye2005,HaKye2012,Kye2013,ChruscinskiSarbicki2014}.
The Schmidt-number interpretation of $k$-positive maps will also be used:
$k$-positive maps are nonnegative on states of Schmidt number at most $k$ and
therefore witness higher Schmidt number when this bound is violated
\cite{TerhalHorodecki2000,SanperaBrussLewenstein2001}.

In this paper we study the maps
\begin{equation}
\Phi_{a,b}^{(d)},\quad
\widetilde\Phi_{a,b}^{(d)}:M_d\longrightarrow M_d,
\end{equation}
and, for $d\ge4$, a family $\Phi_{a,b}^{(d,r)}$ interpolating between their
sparse coupling patterns.  Their Choi matrices are denoted by
$C_{a,b}^{(d)}$, $\widetilde C_{a,b}^{(d)}$, and $C_{a,b}^{(d,r)}$,
respectively.  The qutrit members are related to sparse positive-map families
previously studied in Ref.~\cite{PoderiniEtAlQutrit}, where exact positivity
and nondecomposability thresholds were obtained for representative
three-dimensional slices.  The present analysis identifies patterns that
persist in arbitrary dimension and clarifies how higher positivity,
decomposability, atomicity, and PPT-state geometry change under interpolation.

\begin{figure}[h]
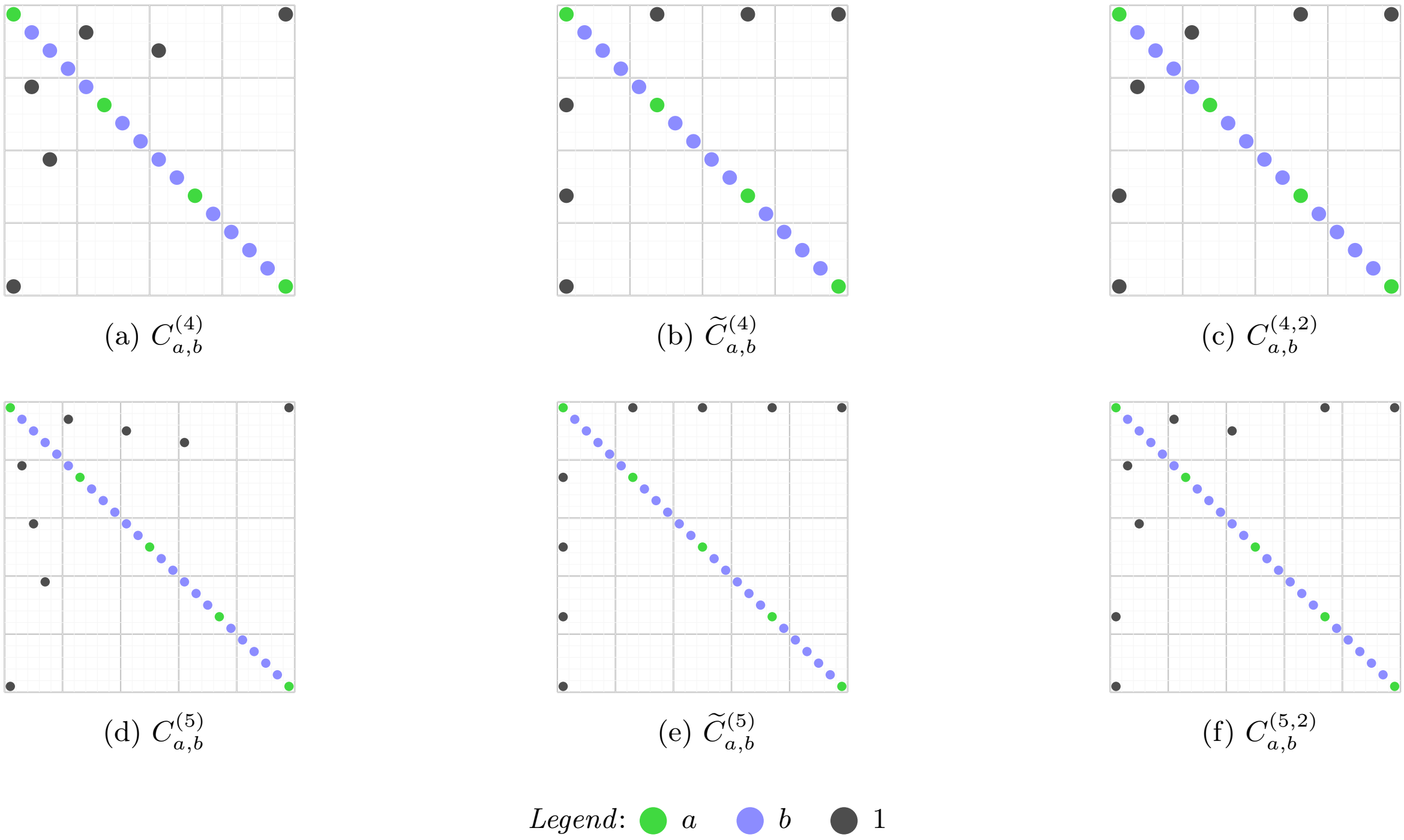

  \centering
  \begin{subfigure}[b]{0.32\textwidth}
    \centering \Choi{1}{4}{0}
    \caption{$C_{a,b}^{(4)}$}
    \label{fig:choi1_4}
  \end{subfigure}\hfill
  \begin{subfigure}[b]{0.32\textwidth}
    \centering \Choi{2}{4}{0}
    \caption{$\widetilde  C_{a,b}^{(4)}$}
    \label{fig:choi2_4}
  \end{subfigure}\hfill
  \begin{subfigure}[b]{0.32\textwidth}
    \centering \Choi{3}{4}{2}
    \caption{$C_{a,b}^{(4,2)}$}
    \label{fig:choi_mix_42}
  \end{subfigure}

  \vspace{1.2em}

  \begin{subfigure}[b]{0.32\textwidth}
    \centering \Choi{1}{5}{0}
    \caption{$C_{a,b}^{(5)}$}
    \label{fig:choi1_5}
  \end{subfigure}\hfill
  \begin{subfigure}[b]{0.32\textwidth}
    \centering \Choi{2}{5}{0}
    \caption{$\widetilde C_{a,b}^{(5)}$}
    \label{fig:choi2_5}
  \end{subfigure}\hfill
  \begin{subfigure}[b]{0.32\textwidth}
    \centering \Choi{3}{5}{2}
    \caption{$C_{a,b}^{(5,2)}$}
    \label{fig:choi_mix_52}
  \end{subfigure}
  
  \vspace{1.2em}
  
  \emph{Legend}:
  \tikz[baseline=-0.6ex]\fill[colA] (0,0) circle (0.15); $\,a\quad$
  \tikz[baseline=-0.6ex]\fill[colB] (0,0) circle (0.15); $\,b\quad$
  \tikz[baseline=-0.6ex]\fill[colOne] (0,0) circle (0.15); $\,1$

  \caption{Compact representation of the Choi matrices $C_{a,b}^{(d)}, \widetilde C_{a,b}^{(d)}, C_{a,b}^{(d,r)}$ for the three families of maps in dimension $d=4$ and $d=5$ and $r=2$.
  Empty cells represent zeros while different colors stand for the value $1$ and the parameters $a$ and $b$.}
  \label{fig:chois}
\end{figure}

The two principal families are specified by the Choi matrices (see Fig.~\ref{fig:chois} for examples in $d=4$ and $d=5$)
\begin{align}
C_{a,b}^{(d)}&=
 a\sum_{i=1}^d \ket{ii}\!\bra{ii}
 + b\sum_{i\neq j}\ket{ij}\!\bra{ij}
 + \sum_{i=2}^{d-1}\bigl(\ket{1i}\!\bra{i1}+\ket{i1}\!\bra{1i}\bigr)
 + \ket{11}\!\bra{dd}+\ket{dd}\!\bra{11},
\label{eq:Cabd-def}\\
\widetilde C_{a,b}^{(d)}&=
 a\sum_{i=1}^d \ket{ii}\!\bra{ii}
 + b\sum_{i\neq j}\ket{ij}\!\bra{ij}
 + \sum_{i=2}^{d}\bigl(\ket{11}\!\bra{ii}+\ket{ii}\!\bra{11}\bigr).
\label{eq:Ctilded-def}
\end{align}
The present families extend the diagonal-anisotropic qutrit construction of Ref.~\cite{PoderiniEtAlQutrit}. A complementary study for uniform diagonal and independently weighted coherence sectors is given in Refs.~\cite{ms1,ms2}.
We refer to the first family $C_{a,b}^{(d)}$ as Choi-type~\cite{Choi1975indexample}.  The second family $\widetilde C_{a,b}^{(d)}$ is called star-shaped
because, on the diagonal subspace
$\operatorname{span}\{\ket{11},\ldots,\ket{dd}\}$, the only off-diagonal
couplings connect $\ket{11}$ to the vectors $\ket{ii}$, $i\ge2$.

For $d\ge4$ and $r\in\{2,\ldots,d-2\}$, the interpolating maps are specified
by (see for example Fig.~\ref{fig:choi_mix_42} and~\ref{fig:choi_mix_52})
\begin{equation}
  C_{a,b}^{(d,r)}
= a\sum_{i=1}^d \ket{ii}\!\bra{ii}
 + b\sum_{i\neq j}\ket{ij}\!\bra{ij}
 + \sum_{i=2}^{d-r}\bigl(\ket{1i}\!\bra{i1}+\ket{i1}\!\bra{1i}\bigr)
 + \sum_{i=d-r+1}^{d}\bigl(\ket{11}\!\bra{ii}+\ket{ii}\!\bra{11}\bigr).
\label{eq:Cabdr-def}
\end{equation}
Thus $r$ counts how many Choi-type couplings are replaced by star-shaped
couplings.  Equations~\eqref{eq:Cabd-def}, \eqref{eq:Ctilded-def}, and
\eqref{eq:Cabdr-def} will be used throughout as the definitions of the
corresponding map families.

The two principal families have the same positivity region but fundamentally
different higher-order behavior.  The star-shaped maps retain a genuine
hierarchy of $k$-positive cones and are decomposable throughout the positive
region.  In the Choi-type family, $2$-positivity already implies complete
positivity, but ordinary positivity contains a substantial indecomposable
sector.  Its exact boundary is obtained by matching an explicit decomposable
construction to two complementary PPT tests: an embedded qutrit test on the
linear branch and a full-dimensional test on the nonlinear branch.  The
Schmidt-number properties of the detecting states then identify the entire
indecomposable sector as atomic.  For the interpolating maps, an additional
star-leaf block yields an exact decomposition matching the corresponding PPT
test and exposes a simple symmetry of the boundary.

The paper is organized as follows.  Section~\ref{sec:preliminaries} recalls the
necessary notions, and Sec.~\ref{sec:positivity} derives the common positivity
region.  Section~\ref{sec:C-family} analyzes the Choi-type maps, including the
collapse of higher positivity, the exact decomposability boundary, and the
geometry and Schmidt-number properties of the detecting PPT states.
Section~\ref{sec:tilde-family} derives the higher-positivity hierarchy of the
star-shaped family and proves that its entire positivity region is
decomposable.  
Finally, Section~\ref{sec:interpolating} combines the two coupling patterns and determines the positivity, higher-positivity, and decomposability properties of the interpolating families.

\section{Preliminaries}
\label{sec:preliminaries}

Let $M_d$ denote the algebra of complex $d\times d$ matrices and let
$\Phi:M_d\to M_d$ be Hermiticity preserving.  The map is positive if
$\Phi(X)\ge0$ whenever $X\ge0$, $k$-positive if
$\operatorname{id}_k\otimes\Phi$ is positive, and completely positive if it
is $k$-positive for every $k$.  Its Choi matrix is
\begin{equation}
C_\Phi=\sum_{i,j=1}^d\ket i\bra j\otimes\Phi(\ket i\bra j)
=(\operatorname{id}_d\otimes\Phi)(\ket\Omega\bra\Omega),
\qquad
\ket\Omega=\sum_{i=1}^d\ket{ii}.
\end{equation}
The map $\Phi$ is positive if and only if $C_\Phi$ is block positive, it is
$k$-positive if and only if $C_\Phi$ is nonnegative on vectors of Schmidt rank
at most $k$, and it is completely positive if and only if $C_\Phi\ge0$
\cite{Jamiolkowski1972,Choi1975}.

Throughout, $\Gamma$ denotes partial transposition on the second tensor factor
in the computational basis.  A positive operator $\rho$ is PPT if
$\rho^\Gamma\ge0$.  A positive map $\Phi$ is decomposable if it is the sum of
a completely positive map and a completely copositive map, equivalently if
\begin{equation}
C_\Phi=P+Q^\Gamma,
\qquad P,Q\ge0.
\end{equation}
Consequently, decomposable maps are nonnegative on the PPT cone.  A
positive map is atomic if it cannot be written as the sum of a
$2$-positive map and a $2$-copositive map.  In Choi form, this means
that $C_\Phi$ cannot be written as $W_1+W_2^\Gamma$ with $W_1,W_2$
$2$-block positive.  The Schmidt number $\operatorname{SN}(\rho)$ is
the least $k$ such that $\rho$ is a finite sum of projectors onto
vectors of Schmidt rank at most $k$
\cite{TerhalHorodecki2000,SanperaBrussLewenstein2001}.

We repeatedly use the following elementary reduction for Hermitian matrices
that are invariant under permutations of a set of equivalent indices.

\begin{lemma}[Permutation-symmetric arrowhead matrices]
\label{lem:symmetric-arrowhead}
Let $m\ge1$, let $\mathbf 1_m=(1,\ldots,1)^{\mathsf T}\in\mathbb C^m$, and set
\begin{equation}
M_m(\alpha,\beta,\gamma,z):=
\begin{pmatrix}
\alpha&z\mathbf 1_m^{\ast}\\
\overline z\mathbf 1_m&(\beta-\gamma)I_m+\gamma J_m
\end{pmatrix},
\qquad J_m:=\mathbf 1_m\mathbf 1_m^{\ast},
\label{eq:symmetric-arrowhead}
\end{equation}
where $\alpha,\beta,\gamma\in\mathbb R$ and $z\in\mathbb C$.  The matrix acts
as $\beta-\gamma$ on $\{0\}\oplus\mathbf 1_m^\perp$.  On the orthogonal
complement of that subspace, in the natural orthonormal basis, its matrix is
\begin{equation}
\begin{pmatrix}
\alpha&\sqrt m\,z\\
\sqrt m\,\overline z&\beta+(m-1)\gamma
\end{pmatrix}.
\label{eq:symmetric-arrowhead-reduction}
\end{equation}
For $m\ge2$, positivity is therefore equivalent to
\begin{equation}
\beta-\gamma\ge0,\qquad \alpha\ge0,\qquad
\beta+(m-1)\gamma\ge0,
\label{eq:symmetric-arrowhead-signs}
\end{equation}
and
\begin{equation}
\alpha\bigl(\beta+(m-1)\gamma\bigr)\ge m|z|^2.
\label{eq:symmetric-arrowhead-determinant}
\end{equation}
For $m=1$, the parameter $\gamma$ drops out and positivity is equivalent to
\begin{equation}
\alpha\ge0,\qquad\beta\ge0,\qquad\alpha\beta\ge|z|^2.
\label{eq:two-by-two-positivity}
\end{equation}
\end{lemma}
\begin{proof}
The matrix $J_m$ vanishes on $\mathbf 1_m^\perp$ and acts as multiplication by
$m$ on $\operatorname{span}\{\mathbf 1_m\}$.  The off-diagonal vector is
orthogonal to $\mathbf 1_m^\perp$, giving the stated orthogonal reduction.
For $m\ge2$, positivity is equivalent to positivity on both invariant
summands, which yields \eqref{eq:symmetric-arrowhead-signs} and
\eqref{eq:symmetric-arrowhead-determinant}.  For $m=1$, the first summand is
zero-dimensional and the usual $2\times2$ criterion gives
\eqref{eq:two-by-two-positivity}.
\end{proof}

We use the following form of the range criterion \cite{Horodecki1997}.

\begin{theorem}[Range criterion]
\label{thm:range-criterion}
Let $\rho$ be a nonzero separable positive semidefinite operator on
$\mathbb C^m\otimes\mathbb C^n$.  Then there exists a family of product
vectors $\{\ket{x_i}\otimes\ket{y_i}\}_i$ such that
\begin{equation}
\Ran\rho=\spanop\{\ket{x_i}\otimes\ket{y_i}\}_i,
\qquad
\Ran\rho^\Gamma=
\spanop\{\ket{x_i}\otimes\ket{\overline{y_i}}\}_i.
\end{equation}
In particular, there exists a nonzero product vector
$\ket x\otimes\ket y\in\Ran\rho$ such that
$\ket x\otimes\ket{\overline y}\in\Ran\rho^\Gamma$.
\end{theorem}
Here $\ket{\overline y}$ denotes coordinatewise conjugation in the same basis
used to define $\Gamma$.

We also recall the associated edge-state terminology.

\begin{definition}[Edge state]
A PPT entangled state $\rho$ is an edge state if there is no nonzero product
vector $\ket x\otimes\ket y\in\Ran\rho$ such that
$\ket x\otimes\ket{\overline y}\in\Ran\rho^\Gamma$.  Equivalently, no
nonzero projector onto a product vector can be subtracted while preserving
both positivity and the PPT property
\cite{Lewenstein2000,HorodeckiLewensteinVidalCirac2000}.
\end{definition}

The range criterion will be used twice: first, to infer entanglement from the
absence of a compatible product vector; and second, to prove the stronger edge
property of the PPT states constructed below.

\section{Common positivity region}
\label{sec:positivity}
We begin by determining the ordinary positivity region of the two principal families. 
The main result of this section (Proposition~\ref{prop:common-positivity}) is that $\Phi_{a,b}^{(d)}$ and $\widetilde\Phi_{a,b}^{(d)}$ share the exact same positivity region in every dimension $d\ge3$, bounded by a linear segment for $a\le b$ and a quadratic boundary for $a\ge b$.
Although their off-diagonal patterns are different, optimizing the local phases of an arbitrary product vector collapses both
expectation values to the same real lower envelope.

\begin{proposition}[Common positivity criterion]
\label{prop:common-positivity}
Let $d\ge 3$. Then the following are equivalent:
\begin{enumerate}
\item[(i)] $\Phi_{a,b}^{(d)}$ is positive, equivalently $C_{a,b}^{(d)}$ is block positive;
\item[(ii)] $\widetilde\Phi_{a,b}^{(d)}$ is positive, equivalently $\widetilde C_{a,b}^{(d)}$ is block positive;
\item[(iii)] $b\ge 0$ and one of the following two conditions holds:
\begin{equation}
\text{\rm (a)}\quad a\le b,\qquad a\ge 0,\qquad b\ge 1-a,
\end{equation}
or
\begin{equation}
\text{\rm (b)}\quad a\ge b,\qquad a^2+(d-2)ab\ge (d-1)(1-b)^2.
\end{equation}
\end{enumerate}
\end{proposition}
\begin{proof}
Let $\ket{x}=(x_1,\dots,x_d)$ and $\ket{y}=(y_1,\dots,y_d)$ be unit vectors, and set
\begin{equation}
\mu_i:=|x_i|\,|y_i|\qquad (i=1,\dots,d).
\end{equation}
Then $\mu_i\ge 0$ and, by Cauchy--Schwarz,
\begin{equation}
\sum_{i=1}^d \mu_i\le
\Bigl(\sum_{i=1}^d |x_i|^2\Bigr)^{1/2}
\Bigl(\sum_{i=1}^d |y_i|^2\Bigr)^{1/2}=1.
\end{equation}
Moreover,
\begin{equation}
\sum_{i\neq j}|x_i|^2|y_j|^2=1-\sum_{i=1}^d \mu_i^2.
\end{equation}
Evaluating on $\ket{12}$ shows immediately that block positivity of either family forces
$b\ge 0$. For both matrices, the diagonal part contributes
\begin{equation}
a\sum_{i=1}^d \mu_i^2+b\sum_{i\ne j}|x_i|^2|y_j|^2
= b+(a-b)\sum_{i=1}^d \mu_i^2.
\end{equation}
The only difference between the two families lies in the off-diagonal couplings. For $C_{a,b}^{(d)}$ we get
\begin{equation}
2\sum_{i=2}^{d-1}\Re\bigl(\overline{x_1}x_i y_1\overline{y_i}\bigr)
+2\Re\bigl(\overline{x_1}x_d\,\overline{y_1}y_d\bigr),
\end{equation}
whereas for $\widetilde C_{a,b}^{(d)}$ we get
\begin{equation}
2\sum_{i=2}^{d}\Re\bigl(\overline{x_1}\,\overline{y_1}x_i y_i\bigr).
\end{equation}
In both cases every summand is bounded below by $-2\mu_1\mu_i$, and
these lower bounds can be attained simultaneously.  Indeed, writing
$x_i=|x_i|e^{\mathrm i\alpha_i}$ and $y_i=|y_i|e^{\mathrm i\beta_i}$, it is enough
to impose
\begin{align}
&\alpha_i-\beta_i \equiv \alpha_1-\beta_1+\pi \pmod{2\pi},
\qquad 2\le i\le d-1,\\
&\alpha_d+\beta_d \equiv \alpha_1+\beta_1+\pi \pmod{2\pi}
\end{align}
for $C_{a,b}^{(d)}$, and 
\begin{equation}
  \alpha_i+\beta_i \equiv \alpha_1+\beta_1+\pi
  \pmod{2\pi}, \qquad 2\le i\le d
\end{equation}
for $\widetilde C_{a,b}^{(d)}$. These conditions can be satisfied
independently for each index.  Hence the common lower envelope is
\begin{equation}
F(\mu_1,\dots,\mu_d):=b+(a-b)\sum_{i=1}^d \mu_i^2
-2\mu_1\sum_{i=2}^d \mu_i.
\end{equation}
Thus it is sufficient for block positivity of either Choi matrix that
\begin{equation}
F(\mu_1,\dots,\mu_d)\ge 0
\qquad\text{for all }\mu_i\ge 0\text{ with }\sum_{i=1}^d \mu_i\le 1.
\label{eq:F-simplex-relaxation}
\end{equation}
This relaxation is also sharp for the present minimization.  Indeed, all
profiles used below to attain a negative minimum satisfy
$\sum_i\mu_i=1$ and are realized by taking
$|x_i|=|y_i|=\sqrt{\mu_i}$, followed by the phase choices described above.
Consequently, whenever one of the final parameter inequalities fails, a
product vector realizes the corresponding negative value of $F$.
Set
\begin{equation}
x:=\mu_1,\qquad s:=\sum_{i=2}^d \mu_i,
\end{equation}
so that $x,s\ge 0$ and $x+s\le 1$.

\medskip
\noindent
\emph{Case 1: $a\le b$.}
Now $a-b\le 0$, so for fixed $x$ and $s$ the quantity $F$ is minimized when $\sum_{i=2}^d \mu_i^2$ is maximal, i.e. when all the mass $s$ sits in one coordinate. Thus
\begin{equation}
F_{\min}(x,s)=b+(a-b)(x^2+s^2)-2xs.
\end{equation}
Let $t:=x+s\in[0,1]$. Since $x^2+s^2=t^2-2xs$,
\begin{equation}
F_{\min}(x,s)=b+(a-b)t^2-2(a-b+1)xs.
\end{equation}
If $a-b+1\le 0$, then the coefficient of $xs$ is nonnegative, so for fixed $t$ the minimum occurs at $xs=0$. Hence
\begin{equation}
F_{\min}(x,s)\ge b+(a-b)t^2\ge b+(a-b)=a,
\end{equation}
because $a-b\le 0$ and $t\le 1$. Thus in this subcase block positivity is equivalent to $a\ge 0$.

If instead $a-b+1\ge 0$, then for fixed $t$ the minimum occurs at the maximal value $xs=t^2/4$, namely at $x=s=t/2$. Therefore
\begin{equation}
F_{\min}(x,s)\ge b+\frac{a-b-1}{2}t^2.
\end{equation}
Since $a-b-1\le 0$, the minimum over $t\in[0,1]$ is attained at $t=1$ and equals
\begin{equation}
\frac{a+b-1}{2}.
\end{equation}
Combining the two subcases, and observing that $a-b+1\le 0$ together with
$a\ge 0$ implies $b\ge a+1\ge 1-a$, we obtain sufficiency of
\begin{equation}
a\ge 0,\qquad b\ge 1-a.
\end{equation}
These conditions are also necessary.  If $a<0$, the product vector
$\ket{11}$ gives expectation value $a$.  If $a+b<1$, choose the realizable profile $\mu_1=\mu_j=1/2$ for some $j\ge2$, with all other $\mu_i=0$,
and choose phases that attain the lower envelope; the resulting expectation is
$(a+b-1)/2<0$.  Hence, throughout the region $a\le b$, block positivity is
equivalent to the two displayed inequalities.

\medskip
\noindent
\emph{Case 2: $a\ge b$.}
Now $a-b\ge 0$, so for fixed $x$ and $s$ the quantity $F$ is minimized when $\sum_{i=2}^d \mu_i^2$ is minimal, i.e. when the mass $s$ is uniformly distributed among the remaining $d-1$ coordinates:
\begin{equation}
\mu_2=\cdots=\mu_d=\frac{s}{d-1}.
\end{equation}
Hence
\begin{equation}
F_{\min}(x,s)=b+(a-b)\left(x^2+\frac{s^2}{d-1}\right)-2xs.
\end{equation}
Write $t:=x+s\in[0,1]$. If $t=0$ then $F_{\min}=b\ge 0$. For $t>0$, set
\begin{equation}
r:=\frac{x}{t}\in[0,1],\qquad 1-r=\frac{s}{t}.
\end{equation}
Then
\begin{equation}
F_{\min}(x,s)=b+t^2\bigl(q(r)-b\bigr),
\end{equation}
where
\begin{equation}
q(r):=b+(a-b)\left(r^2+\frac{(1-r)^2}{d-1}\right)-2r(1-r).
\end{equation}
Since $b\ge 0$, positivity for all $x,s$ with $x+s\le 1$ is equivalent to $q(r)\ge 0$ for all $r\in[0,1]$.
The function $q$ is a strictly convex quadratic polynomial,
\begin{equation}
q(r)=\alpha r^2-2\beta r+\gamma,
\end{equation}
with
\begin{equation}
\alpha=\frac{d(a-b)+2(d-1)}{d-1}>0,
\qquad
\beta=\frac{a-b+d-1}{d-1},
\qquad
\gamma=b+\frac{a-b}{d-1}.
\end{equation}
Its unique minimizer is
\begin{equation}
r_*:=\frac{\beta}{\alpha}=\frac{a-b+d-1}{d(a-b)+2(d-1)}\in(0,1),
\end{equation}
and a direct substitution yields
\begin{equation}
q(r_*)=
\frac{a^2+(d-2)ab-(d-1)(1-b)^2}{d(a-b)+2(d-1)}.
\end{equation}
The denominator is strictly positive, so $q(r)\ge 0$ for all $r\in[0,1]$ if and only if
\begin{equation}
a^2+(d-2)ab\ge (d-1)(1-b)^2.
\end{equation}
If this inequality fails, the realizable profile
\begin{equation}
\mu_1=r_*,
\qquad
\mu_2=\cdots=\mu_d=\frac{1-r_*}{d-1}
\end{equation}
has unit sum and gives the negative value $q(r_*)$.  Together with the test
on $\ket{12}$ for $b\ge0$, this proves necessity as well as sufficiency and
completes the equivalence of \textup{(i)}, \textup{(ii)}, and \textup{(iii)}.
\end{proof}

\section{The Choi-type family $\Phi_{a,b}^{(d)}$}
\label{sec:C-family}
We next analyze the Choi-type family $\Phi_{a,b}^{(d)}$, finding that although its ordinary positivity region coincides with that of the star-shaped family, its behavior beyond positivity is highly rigid.
Specifically, we prove that every level of $k$-positivity above $k=1$ collapses immediately to complete positivity (Sec.~\ref{sec:C-family}.A, Proposition~\ref{thm:C-collapse}), while ordinary positivity contains a nontrivial indecomposable sector in every dimension $d\ge3$.
To determine the exact decomposability boundary $b_{\mathrm{dec}}^{(d)}(a)$ (Proposition~\ref{prop:exact-decomp-boundary}), we match an explicit $P+Q^\Gamma$ construction above the curve (Sec.~\ref{subsec:exact-decomp-boundary}) with two complementary PPT state detectors below it (Sec.~\ref{sec:C-family}.C).
These are embedded qutrit states on the linear branch of the boundary and a full-dimensional two-parameter family $\rho_{x,y}^{(d)}$ on the cubic branch.
Finally, we characterize the geometry and Schmidt number of these detecting states (Sec.~\ref{sec:C-family}.E -- \ref{sec:C-family}.F), proving that they are PPT
edge states of Schmidt number two, which forces atomicity and indecomposability to coincide (Proposition~\ref{prop:exact-atomicity}).

\subsection{Collapse of higher positivity}
\begin{proposition}[Higher positivity collapses for $\Phi_{a,b}^{(d)}$]
\label{thm:C-collapse}
Let $d\ge3$, and let $\Phi_{a,b}^{(d)}$ be the map defined by
\eqref{eq:Cabd-def}.
Then, the following are equivalent:
\begin{enumerate}[(i)]
\item $a\ge 1$ and $b\ge 1$;
\item $\Phi_{a,b}^{(d)}$ is completely positive;
\item $\Phi_{a,b}^{(d)}$ is $2$-positive.
\end{enumerate}
\end{proposition}
\begin{proof}
The implication \textup{(ii)}$\Rightarrow$\textup{(iii)} is immediate from the monotonicity of $k$-positivity. It therefore suffices to prove \textup{(i)}$\Rightarrow$\textup{(ii)} and \textup{(iii)}$\Rightarrow$\textup{(i)}.

\medskip
\noindent
\emph{\textup{(i)}$\Rightarrow$\textup{(ii)}: complete positivity under $a\ge 1$ and $b\ge 1$.}
By the sparse block structure in \eqref{eq:Cabd-def}, after a permutation
of the standard basis the matrix $C_{a,b}^{(d)}$ becomes block diagonal:
\begin{equation}
\begin{pmatrix}a&1\\1&a\end{pmatrix}
\oplus
\bigoplus_{i=2}^{d-1}\begin{pmatrix}b&1\\1&b\end{pmatrix}
\oplus aI_{d-2}\oplus bI_{d^2-3d+4}.
\end{equation}
Each $2\times 2$ block is positive semidefinite exactly when its diagonal entry is at least $1$. Hence $a\ge 1$ and $b\ge 1$ imply $C_{a,b}^{(d)}\ge 0$, so $\Phi_{a,b}^{(d)}$ is completely positive.

\medskip
\noindent
\emph{\textup{(iii)}$\Rightarrow$\textup{(i)}: $2$-positivity forces $a\ge 1$ and $b\ge 1$.}
Assume that $\Phi_{a,b}^{(d)}$ is $2$-positive. Then $C_{a,b}^{(d)}$ is nonnegative on every vector of Schmidt rank at most $2$.
Consider first
\begin{equation}
\psi:=\frac{\ket{11}-\ket{dd}}{\sqrt 2},
\end{equation}
which has Schmidt rank $2$. Only the diagonal entries at $\ket{11}$ and $\ket{dd}$ and the coupling $\ket{11}\!\bra{dd}+\ket{dd}\!\bra{11}$ contribute, so
\begin{equation}
\langle \psi | C_{a,b}^{(d)} |\psi\rangle=a-1.
\end{equation}
Hence $a\ge 1$.

Next, for each $i=2,\dots,d-1$, the vector
\begin{equation}
\psi_i:=\frac{\ket{1i}-\ket{i1}}{\sqrt 2}
\end{equation}
also has Schmidt rank $2$. Here only the diagonal entries $b$ and the coupling $\ket{1i}\!\bra{i1}+\ket{i1}\!\bra{1i}$ contribute, giving
\begin{equation}
\langle \psi_i | C_{a,b}^{(d)} |\psi_i\rangle=b-1.
\end{equation}
Thus $b\ge 1$.

Combining the two steps completes the proof.
\end{proof}

\begin{remark}
Proposition~\ref{thm:C-collapse} shows that, within the family $\Phi_{a,b}^{(d)}$,
all notions of $k$-positivity with $k > 1$ coincide with complete positivity.
The star-shaped family studied in Sec.~\ref{sec:tilde-family} displays the
opposite behavior, with a genuine hierarchy of higher-positivity cones.
\end{remark}

\subsection{Candidate decomposability boundary and decomposable side}
\label{subsec:exact-decomp-boundary}

We now determine the exact boundary between decomposable and
indecomposable maps in the family $\Phi_{a,b}^{(d)}$.  For $d=3$ the
boundary is the line $b=1-a/\sqrt2$, consistently with the qutrit
slice studied in Ref.~\cite{PoderiniEtAlQutrit}.  For $d\ge4$, the boundary
has the same initial linear branch and a subsequent nonlinear branch governed
by a cubic polynomial.

For $d=3$ set
\begin{equation}
 b_{\rm dec}^{(3)}(a):=
 \begin{cases}
 1-\dfrac{a}{\sqrt2},&0\le a\le\sqrt2,\\[2mm]
 0,&a\ge\sqrt2.
 \end{cases}
\end{equation}
For $d\ge4$, call $a_0:=2-\sqrt2$ the unique positive solution of $1-\frac{a}{\sqrt2}=a$.
For $a\in[a_0,\sqrt{d-1}]$, denote by $c_d(a)$ the unique root in $[0,1]$ of
\begin{equation}
\label{eq:Hda-main}
H_{d,a}(c):=(d-3)c^3-\bigl((d-1)a+d-3\bigr)c^2-(d-3)a^2c+a^2(a+d-3)=0.
\end{equation}
We then define
\begin{equation}
\label{eq:bdec-main}
 b_{\rm dec}^{(d)}(a):=
 \begin{cases}
 1-\dfrac{a}{\sqrt2},&0\le a\le a_0,\\[3mm]
 1-c_d(a),&a_0\le a\le\sqrt{d-1},\\[2mm]
 0,&a\ge\sqrt{d-1}.
 \end{cases}
\end{equation}

\begin{lemma}
\label{lem:H-unique-root}
Let $d\ge4$ and $a\in[2-\sqrt2,\sqrt{d-1}]$.  Then $H_{d,a}$ has a unique
root $c_d(a)$ in $[0,1]$.  Moreover,
\begin{equation}
H_{d,a}(c)\ge0
\qquad\Longleftrightarrow\qquad
0\le c\le c_d(a).
\end{equation}
\end{lemma}
\begin{proof}
First notice that
\begin{equation}
H_{d,a}(0)=a^2(a+d-3)>0,
\qquad
H_{d,a}(1)=a(a^2-d+1)\le0.
\end{equation}
Furthermore, its derivative
\begin{equation}
H'_{d,a}(c)=3(d-3)c^2-2\bigl((d-1)a+d-3\bigr)c-(d-3)a^2.
\end{equation}
is an upward-opening quadratic whose constant term is
negative.  
Hence its two real roots have opposite signs.  Moreover,
\begin{equation}
H'_{d,a}(1)=(d-3)(1-a^2)-2(d-1)a<0
\end{equation}
for $a\ge2-\sqrt 2$.   Therefore the positive root of $H'_{d,a}$ lies to the
right of $1$.  It follows that $H'_{d,a}(c)<0$ throughout $[0,1]$, so
$H_{d,a}$ is strictly decreasing there.  The claim follows.
\end{proof}

\begin{proposition}[Decomposable side of the boundary]
\label{prop:C-decomp-exact-side}
Let $d\ge3$, and assume that $\Phi_{a,b}^{(d)}$ is positive.  If
\begin{equation}
 b\ge b_{\rm dec}^{(d)}(a),
\end{equation}
then $\Phi_{a,b}^{(d)}$ is decomposable.
\end{proposition}
\begin{proof}

It is enough to prove the claim for $0\le b\le1$.  Indeed, if $b\ge1$, then
\begin{equation}
C_{a,b}^{(d)}=C_{a,1}^{(d)}+(b-1)\sum_{i\ne j}\ket{ij}\bra{ij},
\end{equation}
and the second summand is positive semidefinite. 
If $a=0$, positivity forces $b\ge1$.  After the preceding reduction, only $(a,b)=(0,1)$ remains;
this point is the limit as $a\downarrow0$ of the decomposable points constructed
below.  Since the cone of decomposable Choi matrices is closed, it is also
decomposable.  We may therefore assume $a>0$.  
Calling $c=1-b$, we construct the explicit decomposition $C_{a,b}^{(d)}=P+Q^\Gamma$ with $P,Q \ge0$.

We define $Q = Q_D + Q_S$, where:  

\begin{align}
Q_D & = u\ket{11}\bra{11}
+a\sum_{i=2}^{d-1}\ket{ii}\bra{ii}
+c\sum_{i=2}^{d-1}\bigl(\ket{11}\bra{ii}+\ket{ii}\bra{11}\bigr)
+w\sum_{\substack{2\le i,j\le d-1\\ i\ne j}}\ket{ii}\bra{jj}\,,\\
Q_S &= b\left(\ket{1d}+\ket{d1}\right)\left(\bra{1d}+\bra{d1}\right)\;,
\end{align}
and where $Q_D$ depends on two additional parameters $u$ and $w$.
The operator $P$ will be simply defined as $P=C_{a,b}^{(d)}-Q^\Gamma$.  

Notice that $Q^\Gamma$ contributes coefficient $c$ to each Choi-type coupling
$\ket{1i}\bra{i1}+\ket{i1}\bra{1i}$, $2\le i\le d-1$, and coefficient $b$ to
the corner coupling $\ket{11}\bra{dd}+\ket{dd}\bra{11}$.

We first check $P\ge0$.  On each $\spanop\{\ket{1i},\ket{i1}\}$
with $2\le i\le d-1$, the restriction of $P$ is
\begin{equation}
\begin{pmatrix}b&1-c\\1-c&b\end{pmatrix}
=
\begin{pmatrix}b&b\\b&b\end{pmatrix}\ge 0.
\end{equation}
For each pair $2\le i<j\le d-1$, the restriction to
$\operatorname{span}\{\ket{ij},\ket{ji}\}$ is
\begin{equation}
\begin{pmatrix}b&-w\\-w&b\end{pmatrix},
\end{equation}
which is positive semidefinite when $\lvert w\rvert\le b$. 
Finally, on $\spanop\{\ket{11},\ket{dd}\}$, the restriction is
\begin{equation}
\begin{pmatrix}a-u&c\\c&a\end{pmatrix},
\end{equation}
which is positive semidefinite if and only if
\begin{equation}
 a-u\ge0,
 \qquad
 a(a-u)\ge c^2.
\label{eq:P-corner-condition-main}
\end{equation}
All other blocks of $P$ are positive diagonal one-dimensional blocks.

We now check $Q\ge0$.  
The block $Q_S$ is positive because $b\ge0$.  
The block $Q_D$ is $M_{d-2}(u,a,w,c)$.
By Lemma~\ref{lem:symmetric-arrowhead}, $Q_D\ge0$ if and only if
\begin{equation}
a-w\ge0,\qquad u\ge0,\qquad a+(d-3)w\ge0,
\end{equation}
and
\begin{equation}
u\bigl(a+(d-3)w\bigr)\ge(d-2)c^2.
\label{eq:Q-condition-main}
\end{equation}
For the choices below the denominator is positive, so the last condition is
equivalently
\begin{equation}
u\ge\frac{(d-2)c^2}{a+(d-3)w}.
\end{equation}

When $d=3$, the $w$-terms are absent and the condition above becomes $u \ge c^2/a$. 
Choosing $u = c^2/a$, the corner condition \eqref{eq:P-corner-condition-main} reduces to $a^2 \ge 2c^2$, i.e.,
$b \ge 1 - a/\sqrt{2}$, which holds for all $b \ge b_{\rm dec}^{(3)}(a)$ (and in particular for every $0 \le b \le 1$ when $a \ge \sqrt{2}$).
For $d \ge 4$ we can distinguish two cases.

\medskip
\noindent
\emph{Case 1: $b\ge a$.}
Choose
\begin{equation}
 w=a,
 \qquad
 u=\frac{c^2}{a}.
\end{equation}
Then $a-w=0$ and the second condition in \eqref{eq:Q-condition-main} is
saturated.  Moreover $|w|=a\le b$.  The only remaining condition is
\eqref{eq:P-corner-condition-main}, which becomes
\begin{equation}
a\left(a-\frac{c^2}{a}\right)\ge c^2,
\end{equation}
that is, $a^2\ge2c^2$. Thus the construction works in this case
whenever
\begin{equation}
b\ge1-\frac{a}{\sqrt2}.
\end{equation}

\medskip
\noindent
\emph{Case 2: $b\le a$.}
Choose
\begin{equation}
 w=b=1-c,
 \qquad
 u=\frac{(d-2)c^2}{a+(d-3)b}.
\end{equation}
Then $a-w=a-b\ge0$, the Schur-complement condition in
\eqref{eq:Q-condition-main} is saturated, and $|w|=b$.  The corner condition~\eqref{eq:P-corner-condition-main} becomes
\begin{equation}
a\left(a-\frac{(d-2)c^2}{a+(d-3)(1-c)}\right)\ge c^2.
\end{equation}
Multiplying by the positive denominator and collecting powers of $c$ gives
precisely
\begin{equation}
H_{d,a}(c)\ge0.
\end{equation}

It remains only to match these two cases with the boundary function.  If
$0\le a\le2-\sqrt2$, then $1-a/\sqrt2\ge a$, so
$b\ge1-a/\sqrt2$ implies $b\ge a$ and Case~1 applies.  If
$2-\sqrt2\le a\le\sqrt{d-1}$ and $b\ge1-c_d(a)$, then
$c=1-b\le c_d(a)$; by Lemma~\ref{lem:H-unique-root}, $H_{d,a}(c)\ge0$.
Thus Case~2 applies when $b\le a$.  If instead $b\ge a$, then
$c\le1-a\le a/\sqrt2$, so Case~1 applies.  Finally, if $a\ge\sqrt{d-1}$,
then for $0\le b\le1$ we have $b\le a$, and
\begin{equation}
H_{d,a}(1)=a(a^2-d+1)\ge0.
\end{equation}
The derivative argument used in Lemma~\ref{lem:H-unique-root} applies
unchanged for $a\ge\sqrt{d-1}$ and shows that $H_{d,a}$ is decreasing on
$[0,1]$.  Hence $H_{d,a}(c)\ge H_{d,a}(1)\ge0$ for every $0\le c\le1$, so
Case~2 applies for every $b\ge0$.  This completes the construction of $P,Q\ge0$.
\end{proof}

\subsection{PPT detectors}
We now construct the PPT states that detect the whole indecomposable
side of the candidate boundary for all dimensions $d\geq 3$.  Compared with
the case $d=3$, for $d\geq 4$ the new ingredient is the symmetric bulk term on
the pairs $\{\ket{ij},\ket{ji}\}$ with $2\le i<j\le d-1$.

For $d\ge3$ and $x,y>0$ define
\begin{align}
R_{x,y}^{(d)}
&=(\ket{11}-x\ket{dd})(\bra{11}-x\bra{dd})
+x\ket{1d}\bra{1d}+x\ket{d1}\bra{d1}
+y\sum_{i=2}^{d-1}(\ket{1i}-\ket{i1})(\bra{1i}-\bra{i1})
\nonumber\\
&
\quad
+y^2\sum_{i=2}^{d-1}\ket{ii}\bra{ii}
+y^2\sum_{2\le i<j\le d-1}(\ket{ij}+\ket{ji})(\bra{ij}+\bra{ji}).
\label{eq:Rxy-new}
\end{align}
For $d=3$ the last sum is empty.  We set
\begin{equation}
\rho_{x,y}^{(d)}:=\frac{R_{x,y}^{(d)}}{\Tr R_{x,y}^{(d)}}.
\end{equation}

\subsubsection{Full-dimensional detection}

\begin{proposition}[Full-dimensional PPT detection]
\label{prop:ppt-detection-full-region}
For every $d\ge3$ and every $x,y>0$, the operator $R_{x,y}^{(d)}$ is PPT.
Moreover
\begin{equation}
\Tr\left(C_{a,b}^{(d)}R_{x,y}^{(d)}\right)
=a(1+x^2)-2(1-b)x
\quad +(d-2)\bigl(a+(d-3)b\bigr)y^2-2(d-2)(1-b)y.
\label{eq:new-expectation}
\end{equation}
Assume in addition that $a>0$ and $0\le b<1$.  Then, for $d\ge4$,
\begin{equation}
\inf_{x,y>0}\Tr\left(C_{a,b}^{(d)}R_{x,y}^{(d)}\right)
=\frac{H_{d,a}(1-b)}{a\bigl(a+(d-3)b\bigr)}.
\label{eq:new-inf-H}
\end{equation}
For $d=3$, under the same assumptions, the infimum is negative exactly when
$b<1-a/\sqrt2$.
\end{proposition}
\begin{proof}
The positivity of $R_{x,y}^{(d)}$ is immediate from its definition as a sum
of positive rank-one operators.  Its partial transpose is
\begin{align}
(R_{x,y}^{(d)})^\Gamma
&=x^2\ket{dd}\bra{dd}
+x(\ket{1d}-\ket{d1})(\bra{1d}-\bra{d1})
+y\sum_{i=2}^{d-1}\bigl(\ket{1i}\bra{1i}+\ket{i1}\bra{i1}\bigr)
\nonumber\\
&\quad
+y^2\sum_{2\le i<j\le d-1}\bigl(\ket{ij}\bra{ij}+\ket{ji}\bra{ji}\bigr)
+\left(\ket{11}-y\sum_{i=2}^{d-1}\ket{ii}\right)
\left(\bra{11}-y\sum_{i=2}^{d-1}\bra{ii}\right),
\label{eq:Rxy-new-PT}
\end{align}
which is positive.  Hence $R_{x,y}^{(d)}$ is PPT.

The trace pairing is obtained by summing the nonzero entries of
$C_{a,b}^{(d)}$. The corner sector contributes
$a(1+x^2)-2(1-b)x$. Each of the $d-2$ antisymmetric sectors contributes
$-2(1-b)y$. The diagonal bulk terms and the symmetric bulk terms contribute
$(d-2)(a+(d-3)b)y^2$. This gives \eqref{eq:new-expectation}.

Put $c=1-b$.  Under the assumptions $a>0$ and $0\le b<1$, both
quadratic coefficients are positive and the stationary point belongs to the
domain $x,y>0$.  The quadratic expression in \eqref{eq:new-expectation} is
therefore minimized at
\begin{equation}
 x=\frac{c}{a},
 \qquad
 y=\frac{c}{a+(d-3)b}.
\end{equation}
The minimum equals
\begin{equation}
 a-\frac{c^2}{a}-\frac{(d-2)c^2}{a+(d-3)b}.
\end{equation}
Multiplying by $a(a+(d-3)b)>0$ gives exactly $H_{d,a}(c)$.  This proves
\eqref{eq:new-inf-H}.  For $d=3$, the same computation gives
$a-2(1-b)^2/a$, which is negative exactly for $b<1-a/\sqrt2$.
\end{proof}

\subsubsection{Embedded qutrit detection}
For $d\ge4$, fix $i_0\in\{2,\ldots,d-1\}$ and let $V_{i_0}:\mathbb
C^3\to\mathbb C^d$ be the isometry
\begin{equation}
V_{i_0}\ket1=\ket1,\qquad V_{i_0}\ket2=\ket{i_0},\qquad V_{i_0}\ket3=\ket d.
\end{equation}
\begin{proposition}[Embedded qutrit PPT detection]
\label{prop:Phi-embedded-qutrit-test}
For $x,y>0$, define
\begin{equation}
\widehat R_{x,y}^{(d;i_0)}=(V_{i_0}\otimes V_{i_0})R_{x,y}^{(3)}
(V_{i_0}^{\ast}\otimes V_{i_0}^{\ast}).
\end{equation}
Then $\widehat R_{x,y}^{(d;i_0)}$ is PPT and
\begin{equation}
\Tr\!\left(C_{a,b}^{(d)}\widehat R_{x,y}^{(d;i_0)}\right)
=a(1+x^2)-2(1-b)x+ay^2-2(1-b)y.
\end{equation}
If $a>0$ and $b<1$, the minimum over $x,y>0$ is
\begin{equation}
a-\frac{2(1-b)^2}{a},
\end{equation}
which is negative exactly when $b<1-a/\sqrt2$.  Consequently every positive
map in this region is indecomposable.
\end{proposition}
\begin{proof}
The selected indices give the exact qutrit compression
\begin{equation}
(V_{i_0}^{\ast}\otimes V_{i_0}^{\ast})C_{a,b}^{(d)}
(V_{i_0}\otimes V_{i_0})=C_{a,b}^{(3)}.
\end{equation}
Since $V_{i_0}$ is real in the computational basis, partial transposition
commutes with the embedding.  The PPT property of $R_{x,y}^{(3)}$, proved in
Proposition~\ref{prop:ppt-detection-full-region}, therefore implies the PPT
property of the embedded operator.  The compression identity reduces the
expectation value to the qutrit one.  Its minimum is attained at
$x=y=(1-b)/a$ and has the stated value.  A decomposable map is nonnegative on
every PPT operator, so a negative expectation proves indecomposability.
\end{proof}

\begin{remark}[Detected regions in the state parameters]
For a fixed Choi witness $C_{a,b}^{(d)}$ with $a>0$ and $0\le b<1$, the region
detected by the full-dimensional family $R_{x,y}^{(d)}$ is the ellipse
\begin{equation}
a\left(x-\frac{1-b}{a}\right)^2
+(d-2)\bigl(a+(d-3)b\bigr)
\left(y-\frac{1-b}{a+(d-3)b}\right)^2
\quad<
\frac{(1-b)^2}{a}
+\frac{(d-2)(1-b)^2}{a+(d-3)b}-a.
\label{eq:full-dimensional-detected-ellipse}
\end{equation}
For $d\ge4$, this ellipse is nonempty if and only if
$H_{d,a}(1-b)<0$.  In the range
$2-\sqrt2\le a\le\sqrt{d-1}$, this condition describes exactly the region
below the nonlinear decomposability boundary $b=1-c_d(a)$.

The embedded qutrit family detects the ellipse
\begin{align}
&a\left(x-\frac{1-b}{a}\right)^2
+a\left(y-\frac{1-b}{a}\right)^2
<\frac{2(1-b)^2}{a}-a.
\label{eq:embedded-detected-ellipse}
\end{align}
It is nonempty if and only if
\begin{equation}
b<1-\frac{a}{\sqrt2}.
\end{equation}
Consequently, for $0<a\le2-\sqrt2$, the embedded qutrit family detects the entire region below the universal linear boundary.  
For $0<a<2-\sqrt2$, the full-dimensional ellipse may also be nonempty, but it need not cover that whole region.  
Thus the two PPT families provide complementary certificates for the two branches of the exact boundary.
\end{remark}

\subsection{Exact decomposability boundary}
The decomposable construction and the two PPT tests now yield the exact result.

\begin{proposition}[Exact decomposability boundary]
\label{prop:exact-decomp-boundary}
Let $d\ge3$, and assume that $\Phi_{a,b}^{(d)}$ is positive. Then
\begin{equation}
\Phi_{a,b}^{(d)}\text{ is decomposable}
\quad\Longleftrightarrow\quad
b\ge b_{\rm dec}^{(d)}(a).
\end{equation}
Equivalently, $\Phi_{a,b}^{(d)}$ is indecomposable if and only if
$b<b_{\rm dec}^{(d)}(a)$.
\end{proposition}
\begin{proof}
Sufficiency follows from Proposition~\ref{prop:C-decomp-exact-side}.  For
$d=3$, indecomposability below the boundary follows from
Proposition~\ref{prop:ppt-detection-full-region}.

Let $d\ge4$.  If $0<a\le2-\sqrt2$ and
$b<1-a/\sqrt2$, Proposition~\ref{prop:Phi-embedded-qutrit-test} provides a PPT
operator with negative expectation value.  If
$2-\sqrt2\le a\le\sqrt{d-1}$ and $b<1-c_d(a)$, then
$1-b>c_d(a)$.  Lemma~\ref{lem:H-unique-root} gives
$H_{d,a}(1-b)<0$, and Proposition~\ref{prop:ppt-detection-full-region}
provides a full-dimensional PPT operator with negative expectation value.
The case $a=0$ is vacuous below the boundary inside the positivity region; for
$a\ge\sqrt{d-1}$ the boundary is zero.  Hence every positive map below the
boundary is indecomposable.
\end{proof}

\begin{figure}[t]
\centering
\includegraphics[width=\linewidth]{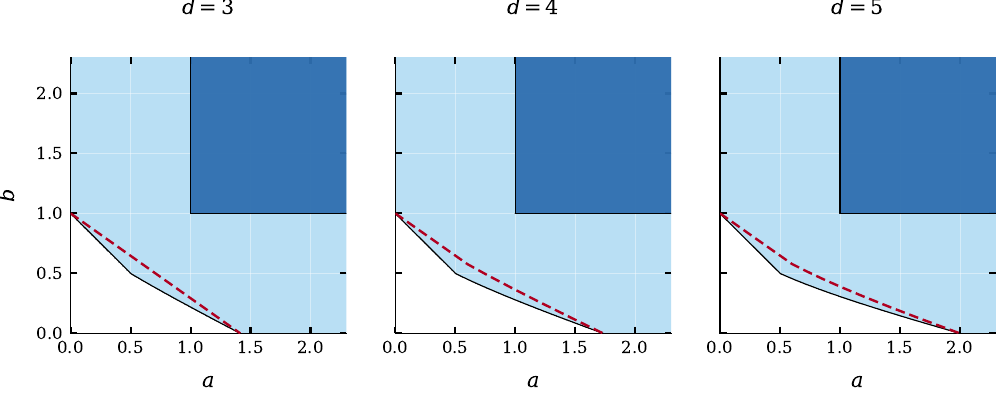}
\caption{For the family $\Phi_{a,b}^{(d)}$, the light blue region is the
positivity region, the darker blue region is the completely positive region,
and the dashed red line is the separating boundary  $b_{\rm
  dec}^{(d)}(a)$ between decomposable and
indecomposable maps of Eq.~\eqref{eq:bdec-main}. The three panels correspond to $d=3,4,5$.}
\label{fig:Phi-d345-exact-regions}
\end{figure}

The resulting positivity, complete-positivity, and exact decomposability
regions for $d=3,4,5$ are shown in Fig.~\ref{fig:Phi-d345-exact-regions}.

\subsection{Geometry of the detecting PPT states}
Having established that $\rho_{x,y}^{(d)}$ detects the entire nonlinear indecomposable branch, we now analyze its geometry within the PPT cone.
We prove that $\rho_{x,y}^{(d)}$ is a PPT edge state in every dimension $d\ge3$ (Proposition~\ref{prop:Rxy-new-edge}) and compute its exact rank (Proposition~\ref{prop:Rxy-new-rank}).
However, their geometrical properties change sharply with dimension: while for $d=3$ every $\rho_{x,y}^{(3)}$ generates an extremal and exposed ray of the PPT cone (Propositions~\ref{thm:rhoxy-d3-extremal} and~\ref{thm:rhoxy-d3-exposed}), for $d\ge4$, explicit PPT perturbations show that the states are no longer extremal (Proposition~\ref{prop:Rxy-new-not-extremal}).

\subsubsection{Edge property}

\begin{proposition}[Edge property]
\label{prop:Rxy-new-edge}
For every $d\ge3$ and every $x,y>0$, the PPT state $\rho_{x,y}^{(d)}$
is an edge state.
\end{proposition}
\begin{proof}
Normalization does not affect ranges, so we work with $R_{x,y}^{(d)}$.  Put
\begin{equation}
B:=\{2,\ldots,d-1\},
\qquad
\ket{\Omega_B}:=\sum_{i\in B}\ket{ii}.
\end{equation}
From \eqref{eq:Rxy-new},
\begin{equation}
\Ran R_{x,y}^{(d)}=
\operatorname{span}\Bigl\{
\ket{11}-x\ket{dd},\ket{1d},\ket{d1},
\ket{1i}-\ket{i1}\ (i\in B),
\ket{ii}\ (i\in B),
\ket{ij}+\ket{ji}\ (2\le i<j\le d-1)
\Bigr\}.
\label{eq:range-new-R}
\end{equation}
Similarly, from \eqref{eq:Rxy-new-PT},
\begin{equation}
  \Ran (R_{x,y}^{(d)})^\Gamma=
  \operatorname{span}\Bigl\{
\ket{dd},\ket{1d}-\ket{d1},
\ket{1i},\ket{i1}\ (i\in B),
\ket{ij},\ket{ji}\ (2\le i<j\le d-1),
\ket{11}-y\ket{\Omega_B}
\Bigr\}.
\label{eq:range-new-PT}
\end{equation}
Suppose that $\ket u\otimes\ket v\in\Ran R_{x,y}^{(d)}$ is a nonzero product
vector.  Write
\begin{equation}
\ket u=\sum_{r=1}^d u_r\ket r,
\qquad
\ket v=\sum_{s=1}^d v_s\ket s.
\end{equation}
The range relations imposed by \eqref{eq:range-new-R} are
\begin{equation}
 u_i v_d=0,
 \qquad
 u_d v_i=0
 \qquad (i\in B),
\end{equation}
\begin{equation}
 u_1v_i+u_i v_1=0
 \qquad (i\in B),
\end{equation}
\begin{equation}
 u_i v_j=u_j v_i
 \qquad (i,j\in B),
\end{equation}
and
\begin{equation}
 u_dv_d=-x\,u_1v_1.
\end{equation}
If at least one $v_i$ with $i\in B$ is nonzero, then $u_d=0$.  The symmetric
rank-one matrix relation on $B\otimes B$ implies that $u_i=\lambda v_i$ for
all $i\in B$.  The antisymmetric relations give $u_1=-\lambda v_1$, and the
corner relation gives $u_1v_1=0$.  Here $\lambda\ne0$: otherwise all $u_i$ with $i\in B$ would vanish, and the
relations above, together with some $v_i\ne0$, would force $u_1=u_d=0$, hence
$u=0$.  Therefore we obtain $u_1=v_1=0$.  Hence the product vector is of
the form
\begin{equation}
\ket r\otimes\ket r,
\qquad
0\ne\ket r\in\operatorname{span}\{\ket i:i\in B\}.
\end{equation}
If instead $v_i=0$ for all $i\in B$, then the relations force $u_i=0$ for
all $i\in B$.  Thus both factors are supported on
$\operatorname{span}\{\ket1,
\ket d\}$ and satisfy $u_dv_d=-xu_1v_1$.

We now exclude both possibilities from the range criterion.  In the first
case, the partially conjugated product vector
$\ket r\otimes\ket{\overline r}$ has nonzero bulk diagonal coefficients
$|r_i|^2\ket{ii}$ but no $\ket{11}$ coefficient.  In
\eqref{eq:range-new-PT}, however, bulk diagonal components occur only through
$\ket{11}-y\ket{\Omega_B}$.  Hence this is impossible.  In the second case,
\begin{equation}
\ket u\otimes\ket{\overline v}
=u_1\overline v_1\ket{11}+u_1\overline v_d\ket{1d}
+u_d\overline v_1\ket{d1}+u_d\overline v_d\ket{dd}.
\end{equation}
Membership in \eqref{eq:range-new-PT} forces
\begin{equation}
 u_1\overline v_1=0,
 \qquad
 u_1\overline v_d+u_d\overline v_1=0.
\end{equation}
Together with $u_dv_d=-xu_1v_1$, these equations force a contradiction unless $u_1 \overline v_1 = u_d \overline v_1 = u_1 \overline v_d = u_d \overline v_d = 0 $.
 
Therefore no product vector satisfies the range criterion,
and $\rho_{x,y}^{(d)}$ is a PPT edge state.
\end{proof}

\subsubsection{Rank structure}

\begin{proposition}[Rank structure]
\label{prop:Rxy-new-rank}
For every $d\ge3$ and every $x,y>0$,
\begin{equation}
\rank\rho_{x,y}^{(d)}=\frac{d^2-d+4}{2},
\qquad
\rank(\rho_{x,y}^{(d)})^\Gamma=d^2-3d+5.
\end{equation}
\end{proposition}
\begin{proof}
The summands in \eqref{eq:Rxy-new} have mutually orthogonal ranges.  Their
ranks are
\begin{equation}
1+2+(d-2)+(d-2)+\binom{d-2}{2}=\frac{d^2-d+4}{2}.
\end{equation}
Similarly, the partial transpose in \eqref{eq:Rxy-new-PT} has ranks
\begin{equation}
1+1+1+2(d-2)+2\binom{d-2}{2}=d^2-3d+5.
\end{equation}
Normalization does not change ranks.
\end{proof}

\subsubsection{Extremality and exposedness for $d=3$}

For $d=3$, every state in the family generates an extremal and exposed ray
of the PPT cone.  We first establish the following range-pair rigidity result. 

\begin{lemma}[Range-pair rigidity for the qutrit family]
\label{lem:qutrit-range-pair-rigidity}
Let $x,y>0$ and put $R=R_{x,y}^{(3)}$. Define
\begin{equation}
S=\operatorname{Ran}R,
\qquad
T=\operatorname{Ran}R^\Gamma .
\end{equation}
Then
\begin{equation}
S=\operatorname{span}\{\ket{s_1},\ket{s_2},\ket{s_3},\ket{s_4},\ket{s_5}\},
\qquad
T=\operatorname{span}\{\ket{t_1},\ket{t_2},\ket{t_3},\ket{t_4},\ket{t_5}\},
\end{equation}
where
\begin{equation}
\begin{array}{lll}
\ket{s_1}=\ket{11}-x\ket{33},& \ket{s_2}=\ket{13},& \ket{s_3}=\ket{31},\\[1mm]
\ket{s_4}=\ket{12}-\ket{21},& \ket{s_5}=\ket{22},&
\end{array}
\end{equation}
and
\begin{equation}
\begin{array}{lll}
\ket{t_1}=\ket{33},& \ket{t_2}=\ket{13}-\ket{31},& \ket{t_3}=\ket{12},\\[1mm]
\ket{t_4}=\ket{21},& \ket{t_5}=\ket{11}-y\ket{22}.&
\end{array}
\end{equation}
Moreover, the real vector space
\begin{equation}
\mathcal V_{S,T}:=
\left\{
H=H^\ast:
\operatorname{Ran}H\subseteq S,
\operatorname{Ran}H^\Gamma\subseteq T
\right\}
\end{equation}
is one-dimensional. More precisely,
 $\mathcal V_{S,T}=\mathbb R R $. 
\end{lemma}

\begin{proof}
The formulae for $S$ and $T$ follow directly from
\begin{equation}
R=(\ket{11}-x\ket{33})(\bra{11}-x\bra{33})
+x\ket{13}\bra{13}+x\ket{31}\bra{31}
+y(\ket{12}-\ket{21})(\bra{12}-\bra{21})
+y^2\ket{22}\bra{22}
\end{equation}
and
\begin{equation}
R^\Gamma
=x(\ket{13}-\ket{31})(\bra{13}-\bra{31})
+x^2\ket{33}\bra{33}
+y\ket{12}\bra{12}+y\ket{21}\bra{21}
+(\ket{11}-y\ket{22})(\bra{11}-y\bra{22}).
\end{equation}
Let $H\in\mathcal V_{S,T}$. Since $H=H^\ast$ and
$\operatorname{Ran}H\subseteq S$, write
\begin{equation}
H=\sum_{\alpha,\beta=1}^5 h_{\alpha\beta}
\ket{s_\alpha}\bra{s_\beta},
\qquad
h_{\beta\alpha}=\overline{h_{\alpha\beta}}.
\end{equation}
The condition $\operatorname{Ran}H^\Gamma\subseteq T$ is equivalent to the
vanishing of all rows and columns of $H^\Gamma$ along
\begin{equation}
T^\perp=\operatorname{span}\{\ket{23},\ket{32},
\ket{13}+\ket{31},y\ket{11}+\ket{22}\}.
\end{equation}
Comparing the corresponding matrix entries gives
\begin{equation}
h_{\alpha\beta}=0\quad(\alpha\neq\beta),
\qquad
h_{22}=xh_{11},\quad h_{33}=xh_{11},\quad
h_{44}=yh_{11},\quad h_{55}=y^2h_{11}.
\end{equation}
Therefore
\begin{equation}
H=h_{11}\Bigl(
\ket{s_1}\bra{s_1}
+x\ket{s_2}\bra{s_2}
+x\ket{s_3}\bra{s_3}
+y\ket{s_4}\bra{s_4}
+y^2\ket{s_5}\bra{s_5}
\Bigr)=h_{11}R,
\end{equation}
which proves $\mathcal V_{S,T}=\mathbb R R$.
\end{proof}
\begin{proposition}[Extremality of the qutrit edge states]
\label{thm:rhoxy-d3-extremal}
Let $x,y>0$. Then the PPT state $\rho_{x,y}^{(3)}$ generates an
extremal ray of the PPT cone in $M_3\otimes M_3$.
\end{proposition}

\begin{proof}
It is enough to work with the unnormalized operator $R:=R_{x,y}^{(3)}$.
Let
\begin{equation}
R=A+B,
\qquad A,B\in\mathrm{PPT}.
\end{equation}
Since $0\le A,B\le R$, positivity implies
\begin{equation}
\operatorname{Ran}A,\operatorname{Ran}B\subseteq \operatorname{Ran}R.
\end{equation}
Applying the same argument to
$R^\Gamma=A^\Gamma+B^\Gamma$ gives
\begin{equation}
\operatorname{Ran}A^\Gamma,\operatorname{Ran}B^\Gamma
\subseteq \operatorname{Ran}R^\Gamma.
\end{equation}
Hence $A,B\in\mathcal V_{S,T}$, with $S=\operatorname{Ran}R$ and
$T=\operatorname{Ran}R^\Gamma$. By
Lemma~\ref{lem:qutrit-range-pair-rigidity}, $A=\alpha R$ and
$B=\beta R$ for some real $\alpha,\beta$. Since $A,B\ge0$, one has
$\alpha,\beta\ge0$. Thus every PPT decomposition of $R$ is trivial, so
$R$ spans an extremal ray. Normalizing $R$ gives the same ray as
$\rho_{x,y}^{(3)}$.
\end{proof}
\begin{proposition}[Exposedness of the qutrit PPT edge states]
\label{thm:rhoxy-d3-exposed}
Let $x,y>0$. Then the PPT state $\rho_{x,y}^{(3)}$ generates an exposed
ray of the PPT cone in $M_3\otimes M_3$.
\end{proposition}

\begin{proof}
Let $R:=R_{x,y}^{(3)}$ and put
\begin{equation}
S:=\operatorname{Ran}R,
\qquad
T:=\operatorname{Ran}R^\Gamma .
\end{equation}
Let $P_{S^\perp}$ and $P_{T^\perp}$ be the orthogonal projections onto the
orthogonal complements of $S$ and $T$, and define
\begin{equation}
W_{x,y}:=P_{S^\perp}+\bigl(P_{T^\perp}\bigr)^\Gamma .
\end{equation}
This witness is decomposable. Hence, for every PPT operator $\sigma$,
\begin{equation}
\Tr(W_{x,y}\sigma)
=
\Tr(P_{S^\perp}\sigma)+\Tr(P_{T^\perp}\sigma^\Gamma)
\ge0.
\end{equation}
Also $\Tr(W_{x,y}R)=0$, because $\operatorname{Ran}R=S$ and
$\operatorname{Ran}R^\Gamma=T$.

If $\sigma\in\mathrm{PPT}$ satisfies $\Tr(W_{x,y}\sigma)=0$, then both
nonnegative terms above vanish. Hence
\begin{equation}
\operatorname{Ran}\sigma\subseteq S,
\qquad
\operatorname{Ran}\sigma^\Gamma\subseteq T.
\end{equation}
By Lemma~\ref{lem:qutrit-range-pair-rigidity}, $\sigma=\lambda R$ for
some real $\lambda$, and positivity gives $\lambda\ge0$. Consequently
\begin{equation}
\{\sigma\in\mathrm{PPT}:\Tr(W_{x,y}\sigma)=0\}
=
\{\lambda R:\lambda\ge0\}.
\end{equation}
Thus $W_{x,y}$ exposes precisely the ray generated by $R$, equivalently
by the normalized state $\rho_{x,y}^{(3)}$.
\end{proof}
\begin{remark}[The exposing witness and its role]
For $d=3$, the exposed ray generated by $\rho_{x,y}^{(3)}$ is exposed by
the decomposable witness
\begin{equation}
W_{x,y}:=P_{S^\perp}+\bigl(P_{T^\perp}\bigr)^\Gamma,
\end{equation}
where
\begin{equation}
S=\operatorname{Ran}R_{x,y}^{(3)},\qquad
T=\operatorname{Ran}\bigl(R_{x,y}^{(3)}\bigr)^\Gamma.
\end{equation}
More explicitly,
\begin{equation}
P_{S^\perp}
=
\ket{23}\bra{23}
+\ket{32}\bra{32}
+\frac12(\ket{12}+\ket{21})(\bra{12}+\bra{21})
+\frac1{1+x^2}(x\ket{11}+\ket{33})(x\bra{11}+\bra{33}),
\end{equation}
and
\begin{equation}
P_{T^\perp}
=
\ket{23}\bra{23}
+\ket{32}\bra{32}
+\frac12(\ket{13}+\ket{31})(\bra{13}+\bra{31})
+\frac1{1+y^2}(y\ket{11}+\ket{22})(y\bra{11}+\bra{22}).
\end{equation}
Thus $W_{x,y}=P+Q^\Gamma$ with $P,Q\ge0$, so $W_{x,y}$ is
nonnegative on the whole PPT cone. Its zero set on the PPT cone is
precisely
\begin{equation}
\{\lambda R_{x,y}^{(3)}:\lambda\ge0\},
\end{equation}
and therefore it exposes the ray generated by $R_{x,y}^{(3)}$, or
equivalently by the normalized state $\rho_{x,y}^{(3)}$.

This witness has a different role from the indecomposable witnesses
$C_{a,b}^{(3)}$. The witnesses $C_{a,b}^{(3)}$ detect PPT entanglement,
and hence must be indecomposable whenever they have negative expectation
on a PPT state. By contrast, $W_{x,y}$ is decomposable and therefore
cannot detect PPT entanglement; instead, it is a supporting functional
for the PPT cone itself, whose purpose is to expose the boundary ray
containing $\rho_{x,y}^{(3)}$.
\end{remark}

\subsubsection{Non-extremality for $d\ge4$}
\begin{proposition}[Non-extremality in higher dimensions]
\label{prop:Rxy-new-not-extremal}
For every $d\ge4$ and every $x,y>0$, the PPT edge state
$\rho_{x,y}^{(d)}$ is not extremal in the PPT cone.  Consequently it is not
exposed.
\end{proposition}
\begin{proof}
Since $d\ge4$, choose distinct $i,j\in\{2,\ldots,d-1\}$ and set
\begin{equation}
H_{ij}:=\ket{ii}\bra{jj}+\ket{jj}\bra{ii}.
\end{equation}
On $\operatorname{span}\{\ket{ii},\ket{jj}\}$, the restriction of
$R_{x,y}^{(d)}$ is $y^2I_2$.  Therefore
$R_{x,y}^{(d)}\pm\varepsilon H_{ij}\ge0$ for sufficiently small
$\varepsilon>0$.  Moreover
\begin{equation}
H_{ij}^\Gamma=\ket{ij}\bra{ji}+\ket{ji}\bra{ij},
\end{equation}
and on $\operatorname{span}\{\ket{ij},\ket{ji}\}$ the restriction of
$(R_{x,y}^{(d)})^\Gamma$ is again $y^2I_2$.  Hence the two partial transposes
also remain positive for small $\varepsilon$.  Thus
\begin{equation}
R_{x,y}^{(d)}=\frac12\bigl(R_{x,y}^{(d)}+\varepsilon H_{ij}\bigr)
+\frac12\bigl(R_{x,y}^{(d)}-\varepsilon H_{ij}\bigr)
\end{equation}
is a nontrivial decomposition inside the PPT cone.  Hence the ray is not
extremal.  Since exposed rays are extremal, it is not exposed.
\end{proof}

\subsection{Schmidt number and atomicity}

\begin{lemma}[Schmidt number two for the state and its partial transpose]
\label{lem:Rxy-new-SN-two}
For every $d\ge3$ and every $x,y>0$,
\begin{equation}
\operatorname{SN}(\rho_{x,y}^{(d)})=2,
\qquad
\operatorname{SN}\bigl((\rho_{x,y}^{(d)})^\Gamma\bigr)=2.
\end{equation}
\end{lemma}
\begin{proof}
The decomposition \eqref{eq:Rxy-new} is a sum of projectors onto vectors of
Schmidt rank at most two.  Hence $\operatorname{SN}(\rho_{x,y}^{(d)})\le2$.
Since $\rho_{x,y}^{(d)}$ is edge, it is entangled, so its Schmidt number is
not one.

For the partial transpose, isolate the block
\begin{equation}
\sigma
=y\sum_{i=2}^{d-1}\bigl(\ket{1i}\bra{1i}+\ket{i1}\bra{i1}\bigr)
+y^2\sum_{2\le i<j\le d-1}\bigl(\ket{ij}\bra{ij}+\ket{ji}\bra{ji}\bigr)
\quad
+\left(\ket{11}-y\sum_{i=2}^{d-1}\ket{ii}\right)
\left(\bra{11}-y\sum_{i=2}^{d-1}\bra{ii}\right).
\end{equation}
For independent uniform phases $\theta_i$, define
\begin{equation}
\ket{\alpha(\theta)}=\ket1+\sqrt y\sum_{i=2}^{d-1}e^{i\theta_i}\ket i,
\qquad
\ket{\beta(\theta)}=\ket1-\sqrt y\sum_{i=2}^{d-1}e^{-i\theta_i}\ket i.
\end{equation}
The phase average gives
\begin{equation}
\sigma=\mathbb E_\theta
\left[\ket{\alpha(\theta)}\ket{\beta(\theta)}
\bra{\alpha(\theta)}\bra{\beta(\theta)}\right],
\end{equation}
so $\sigma$ is separable.  The remaining terms in
$(R_{x,y}^{(d)})^\Gamma$ are $x^2\ket{dd}\bra{dd}$ and the rank-one
projector onto $\ket{1d}-\ket{d1}$.  Hence
$\operatorname{SN}((\rho_{x,y}^{(d)})^\Gamma)\le2$. If the partial transpose
were separable, then partial transposing a separable decomposition would make
$\rho_{x,y}^{(d)}$ separable, a contradiction.  Thus both Schmidt numbers are
exactly two.
\end{proof}

\begin{proposition}[Properties of the embedded qutrit states]
\label{prop:Phi-embedded-qutrit-properties}
For $d\ge4$, the state $\widehat R_{x,y}^{(d;i_0)}$ is a PPT edge state and
\begin{equation}
\operatorname{SN}(\widehat R_{x,y}^{(d;i_0)})=2,\qquad
\operatorname{SN}((\widehat R_{x,y}^{(d;i_0)})^\Gamma)=2.
\end{equation}
\end{proposition}
\begin{proof}
Local coordinate isometries preserve Schmidt rank and Schmidt number, so the
Schmidt-number statement follows from Lemma~\ref{lem:Rxy-new-SN-two}.  Any
product vector satisfying the range criterion for the embedded state would,
after applying $V_{i_0}^{\ast}\otimes V_{i_0}^{\ast}$, satisfy the range
criterion for $R_{x,y}^{(3)}$.  This contradicts
Proposition~\ref{prop:Rxy-new-edge}, proving the edge property.
\end{proof}

\begin{lemma}[Atomicity criterion]
\label{lem:atomicity-duality-new}
Let $W=C_\Phi$ be the block-positive Choi matrix of a positive map $\Phi$.
If there exists a PPT state $\rho$ such that
\begin{equation}
\operatorname{SN}(\rho)\le2,
\qquad
\operatorname{SN}(\rho^\Gamma)\le2,
\qquad
\Tr(W\rho)<0,
\end{equation}
then $\Phi$ is atomic; equivalently, $W$ is an atomic entanglement witness.
\end{lemma}
\begin{proof}
If $\Phi$ were non-atomic, then
$W=W_1+W_2^\Gamma$ with $W_1,W_2$ two-block-positive.  The Schmidt-number
assumptions imply
\begin{equation}
\Tr(W\rho)=\Tr(W_1\rho)+\Tr(W_2\rho^\Gamma)\ge0,
\end{equation}
contradicting the hypothesis.
\end{proof}

\begin{proposition}[Exact atomicity region]
\label{prop:exact-atomicity}
Let $d\ge3$ and assume that $\Phi_{a,b}^{(d)}$ is positive. Then
\begin{equation}
\Phi_{a,b}^{(d)}\text{ is atomic}
\quad\Longleftrightarrow\quad
\Phi_{a,b}^{(d)}\text{ is indecomposable}
\quad\Longleftrightarrow\quad
b<b_{\rm dec}^{(d)}(a).
\end{equation}
\end{proposition}
\begin{proof}
For $d=3$, the qutrit detector in
Proposition~\ref{prop:ppt-detection-full-region} applies.  For $d\ge4$, the
linear branch is detected by Proposition~\ref{prop:Phi-embedded-qutrit-test},
whose state has the required Schmidt numbers by
Proposition~\ref{prop:Phi-embedded-qutrit-properties}; the cubic branch is
detected by Proposition~\ref{prop:ppt-detection-full-region}, with the
Schmidt-number statement supplied by Lemma~\ref{lem:Rxy-new-SN-two}.
Lemma~\ref{lem:atomicity-duality-new} therefore gives atomicity throughout the
indecomposable region.  Conversely, atomic maps are indecomposable, and the
exact region is given by Proposition~\ref{prop:exact-decomp-boundary}.
\end{proof}
\section{The star-shaped family $\widetilde\Phi_{a,b}^{(d)}$}
\label{sec:tilde-family}
We now turn to the star-shaped family $\widetilde\Phi_{a,b}^{(d)}$.
Although it has the same positivity region as the Choi-type family $\Phi_{a,b}^{(d)}$, its behavior beyond ordinary positivity is essentially opposite.
Instead of the collapse established in Proposition~\ref{thm:C-collapse}, the maps $\widetilde\Phi_{a,b}^{(d)}$ exhibit a genuine hierarchy of $k$-positivity.
On the other hand, the entire positivity region is decomposable.
Specifically we derive necessary and sufficient conditions for $k$-positivity across all $2\le k\le d-1$ (Proposition~\ref{thm:tilde-general-k}), together with simplified criteria for complete positivity and the endpoint $k=d-1$ (Propositions~\ref{prop:tilde-cp} and~\ref{prop:tilde-endpoints}), proving that the family supports a genuine, strictly nested hierarchy of $k$-positivity cones.
Conversely, we construct an explicit $C_1+C_2^\Gamma$ decomposition showing that $\widetilde\Phi_{a,b}^{(d)}$ is decomposable throughout its entire positivity region (Proposition~\ref{prop:tilde-decomp-full}).

Under the Choi--Jamio\l{}kowski correspondence, a $k$-positive map has a
$k$-block-positive Choi matrix and is therefore nonnegative on every state of
Schmidt number at most $k$.  Consequently, if the Choi matrix of a
$k$-positive map has negative expectation value on a state $\rho$, then
\begin{equation}
\operatorname{SN}(\rho)\ge k+1.
\end{equation}
More specifically, if the map is $k$-positive but not $(k+1)$-positive, then
there exists a vector $\ket\psi$ of Schmidt rank exactly $k+1$ such that
\begin{equation}
\langle\psi|C_\Phi|\psi\rangle<0.
\end{equation}
Thus $C_\Phi$ is a witness of entanglement with Schmidt number $k+1$.  This
observation applies, in particular, to the nontrivial successive levels of the
$k$-positivity hierarchies studied below.

\subsection{Higher positivity}
\subsubsection{General criterion}
\begin{proposition}[General $k$-positivity criterion for $\widetilde\Phi_{a,b}^{(d)}$]
\label{thm:tilde-general-k}
Let $d\ge3$, let $2\le k\le d-1$, and let
$\widetilde\Phi_{a,b}^{(d)}$ be the map defined by
\eqref{eq:Ctilded-def}.
Define
\begin{equation}
L_k(a,b):=(k-1)a+(d-k)b,
\qquad
N_k(a,b):=k(a-b)^2+d\,b(a-b)+(d-1)(2b-k).
\end{equation}
Then $\widetilde\Phi_{a,b}^{(d)}$ is $k$-positive if and only if
\begin{equation}
b\ge 0,\qquad a\ge \sqrt{k-1},
\end{equation}
and, in addition, one of the following holds:
\begin{enumerate}
\item[(i)] $a\le b$;
\item[(ii)] $a\ge b$, and either one of the following two cases holds:
\begin{align}
\text{\rm (a)}\quad & L_k(a,b)\ge d-1
\quad\text{and}\quad
 a\,L_k(a,b)\ge (d-1)(k-1),\\
\text{\rm (b)}\quad &L_k(a,b)< d-1
\quad\text{and}\quad
N_k(a,b)\ge 0.
\end{align}
\end{enumerate}
Equivalently, in the region $a\ge b$, $k$-positivity is equivalent to
\begin{equation}
h_k(p)\ge 0
\qquad\text{for all }0<p\le 1,
\end{equation}
where
\begin{equation}
\label{eq:hk-general}
h_k(p):=
a-b+\frac{b}{p}
-
\frac{(d-1)(k-p)}{(a-b)(k-p)+(d-1)b}.
\end{equation}
\end{proposition}
\begin{proof}
We use the standard compression criterion: $\widetilde\Phi_{a,b}^{(d)}$ is $k$-positive if and only if
\begin{equation}
(I_d\otimes P)\,\widetilde C_{a,b}^{(d)}\,(I_d\otimes P)\ge 0
\end{equation}
for every rank-$k$ projection $P$ on $\mathbb C^d$.

\medskip
\noindent
\emph{Step 1: universal necessary conditions.}
Evaluating on $\ket{12}$ gives $\langle 12|\widetilde C_{a,b}^{(d)}|12\rangle=b$, hence every $k$-positive map in the family satisfies $b\ge 0$. Next, let $P_k$ be the projection onto $\operatorname{span}\{\ket{1},\dots,\ket{k}\}$. The compression $(I_d\otimes P_k)\widetilde C_{a,b}^{(d)}(I_d\otimes P_k)$ leaves invariant the diagonal subspace
\begin{equation}
\mathcal D_k:=\operatorname{span}\{\ket{11},\ket{22},\dots,\ket{kk}\},
\end{equation}
on which it acts as
\begin{equation}
\begin{pmatrix}
 a & 1 & 1 & \cdots & 1\\
 1 & a & 0 & \cdots & 0\\
 1 & 0 & a & \cdots & 0\\
 \vdots & \vdots & \vdots & \ddots & \vdots\\
 1 & 0 & 0 & \cdots & a
\end{pmatrix}.
\end{equation}
This is $M_{k-1}(a,a,0,1)$. Lemma~\ref{lem:symmetric-arrowhead} gives $a^2\ge k-1$ and $a\ge 0$. Therefore $b\ge 0$ and $a\ge \sqrt{k-1}$ are necessary for $k$-positivity.

\medskip
\noindent
\emph{Step 2: Reduction to a scalar matrix.}
Let $P$ be an arbitrary rank-$k$ projection on $\mathbb C^d$ and define
\begin{equation}
\ket{\phi_i}:=P\ket{i},\qquad p_i:=\langle\phi_i|\phi_i\rangle=\langle i|P|i\rangle,
\qquad i=1,\dots,d.
\end{equation}
Then $0\le p_i\le 1$ and $\sum_{i=1}^d p_i=k$.
With respect to the first tensor factor, the compressed operator is the block matrix $[A_{ij}]_{i,j=1}^d$ with
\begin{equation}
A_{ii}=bP+(a-b)\ket{\phi_i}\!\bra{\phi_i},
\end{equation}
\begin{equation}
A_{1i}=\ket{\phi_1}\!\bra{\phi_i},
\qquad
A_{i1}=\ket{\phi_i}\!\bra{\phi_1},
\qquad
A_{ij}=0\quad(i,j\ge 2,\ i\neq j).
\end{equation}
Take arbitrary vectors $\ket{x_i}\in\operatorname{Ran}P$ and set
\begin{equation}
\nu_i:=\langle \phi_i|x_i\rangle\in\mathbb C.
\end{equation}
If $p_i=0$, then $\ket{\phi_i}=0$ and hence $\nu_i=0$; if $p_i>0$, Cauchy--Schwarz gives
\begin{equation}
|\nu_i|^2\le p_i\|x_i\|^2,
\qquad\text{so}\qquad
\|x_i\|^2\ge \frac{|\nu_i|^2}{p_i}.
\end{equation}
Therefore, for $\ket{\xi}=\sum_{i=1}^d \ket{i}\otimes\ket{x_i}$,
\begin{align}
\label{eq:tilde-kpos-lower-bound-fixed}
\langle\xi |(I_d\otimes P)\widetilde C_{a,b}^{(d)}(I_d\otimes P) | \xi\rangle
&=
\sum_{i=1}^d\Bigl(b\|x_i\|^2+(a-b)|\nu_i|^2\Bigr)
+2\Re\!\left(\overline{\nu_1}\sum_{i=2}^d \nu_i\right)\notag\\
&\ge
\sum_{\{i:\,p_i>0\}}\left(a-b+\frac{b}{p_i}\right)|\nu_i|^2
+2\Re\!\left(\overline{\nu_1}\sum_{i=2}^d \nu_i\right).
\end{align}
The bound is sharp: for any prescribed scalars $\nu_i$ satisfying $\nu_i=0$ whenever $p_i=0$, equality is attained by choosing
\begin{equation}
\ket{x_i}=
\begin{cases}
\dfrac{\nu_i}{p_i}\ket{\phi_i},& p_i>0,\\[2mm]
0,& p_i=0.
\end{cases}
\end{equation}

If $p_1=0$, then $\nu_1=0$ and the right-hand side of \eqref{eq:tilde-kpos-lower-bound-fixed} is trivially nonnegative. We may therefore assume $p_1>0$.
Thus, after deleting the zero rows and columns, and relabeling the indices $i\ge 2$ with $p_i>0$ as $2,\dots,m$, positivity of the compression is equivalent to positivity of the scalar Hermitian matrix
\begin{equation}
H=
\begin{pmatrix}
 c_1 & 1 & \cdots & 1\\
 1 & c_2 & & 0\\
 \vdots & & \ddots & \vdots\\
 1 & 0 & \cdots & c_m
\end{pmatrix},
\qquad
c_i:=a-b+\frac{b}{p_i},
\end{equation}
where $m$ is the number of nonzero $p_i$.

Under the standing assumptions $b\ge 0$ and $a\ge \sqrt{k-1}$, every finite $c_i$ is strictly positive. Hence the Schur complement yields
\begin{equation}
\label{eq:star-general-fixed}
H\ge 0
\iff
c_1\ge \sum_{i=2}^m \frac{1}{c_i}.
\end{equation}

\medskip
\noindent
\emph{Step 3: the region $a\le b$.}
Define
\begin{equation}
\psi(p):=\frac{p}{(a-b)p+b},\qquad 0\le p\le 1,
\end{equation}
with the convention $\psi(0)=0$. Since $a\le b$, the function $\psi$ is increasing and convex on $[0,1]$.
Fix $p_1=p\in(0,1]$. Then
\begin{equation}
\sum_{i=2}^d p_i=k-p,\qquad 0\le p_i\le 1.
\end{equation}
By convexity, the sum $\sum_{i=2}^d \psi(p_i)$ is maximized at an extreme point of this polytope, namely at a point with $k-1$ entries equal to $1$, one entry equal to $1-p$, and the remaining entries equal to $0$. Therefore
\begin{equation}
\sum_{i=2}^m \frac{1}{c_i}=
\sum_{i=2}^d \psi(p_i)
\le (k-1)\psi(1)+\psi(1-p).
\end{equation}
Since
\begin{equation}
\psi(1)=\frac{1}{a},
\qquad
\psi(1-p)=\frac{1-p}{a-(a-b)p},
\end{equation}
it is enough for \eqref{eq:star-general-fixed} to have
\begin{equation}
\label{eq:case1-aux-fixed}
c_1= a-b+\frac{b}{p}
\ge
\frac{k-1}{a}+\frac{1-p}{a-(a-b)p}.
\end{equation}
Now
\begin{equation}
a-b+\frac{b}{p}=
\frac{a}{p}+\left(\frac{1}{p}-1\right)(b-a)
\ge \frac{a}{p},
\end{equation}
and, because $a\le b$,
\begin{equation}
a-(a-b)p=a+(b-a)p\ge a,
\qquad\text{so}\qquad
\frac{1-p}{a-(a-b)p}\le \frac{1-p}{a}.
\end{equation}
Hence the right-hand side of \eqref{eq:case1-aux-fixed} is bounded above by
\begin{equation}
\frac{k-1}{a}+\frac{1-p}{a}=\frac{k-p}{a}.
\end{equation}
Thus it is enough to require
\begin{equation}
\frac{a}{p}\ge \frac{k-p}{a}
\qquad\Longleftrightarrow\qquad
 a^2\ge p(k-p).
\end{equation}
Since $k\ge 2$, the function $p\mapsto p(k-p)$ is increasing on $[0,1]$, hence
\begin{equation}
p(k-p)\le k-1.
\end{equation}
Therefore $a\ge \sqrt{k-1}$ is sufficient. Combined with Step~1, this shows that in the region $a\le b$ no further condition is needed.

\medskip
\noindent
\emph{Step 4: the region $a\ge b$.}
If $b=0$, then every finite coefficient equals $c_i=a$, and \eqref{eq:star-general-fixed} reduces to
\begin{equation}
a\ge \frac{m-1}{a},
\end{equation}
where $m$ is the number of nonzero $p_i$. Since $m$ can be as large as $d$, this is equivalent to
\begin{equation}
a^2\ge d-1.
\end{equation}
This agrees with the two branches stated in the theorem:
\begin{equation}
L_k(a,0)=(k-1)a,
\qquad
N_k(a,0)=k(a^2-d+1).
\end{equation}
Assume now that $a\ge b>0$. Then the same function $\psi$ is increasing and concave on $[0,1]$.
Fix again $p_1=p\in(0,1]$. Since $\sum_{i=2}^d p_i=k-p$, Jensen's inequality gives
\begin{equation}
\sum_{i=2}^m \frac{1}{c_i}
=
\sum_{i=2}^d \psi(p_i)
\le
(d-1)\,\psi\!\left(\frac{k-p}{d-1}\right)
=
\frac{(d-1)(k-p)}{(a-b)(k-p)+(d-1)b}.
\end{equation}
This bound is sharp: equality is attained for the diagonal profile
\begin{equation}
p_2=\cdots=p_d=\frac{k-p}{d-1},
\end{equation}
which is realized by a rank-$k$ projection thanks to the Schur--Horn
theorem (indeed, a vector $p\in [0,1]^d$ with $\sum_i p_i=k$ is the
diagonal of a rank-$k$ projection if and only if it is majorized by
$(1,\dots,1,0,\dots,0)$). Consequently, in the region $a\ge
b>0$, condition \eqref{eq:star-general-fixed} is equivalent to
\begin{equation}
a-b+\frac{b}{p}
\ge
\frac{(d-1)(k-p)}{(a-b)(k-p)+(d-1)b}
\qquad\text{for all }0<p\le 1,
\end{equation}
that is, to
\begin{equation}
h_k(p)\ge 0\qquad\text{for all }0<p\le 1.
\end{equation}
Differentiating \eqref{eq:hk-general} gives
\begin{equation}
h_k'(p)=
b\left(
\frac{(d-1)^2}{\bigl((a-b)(k-p)+(d-1)b\bigr)^2}-\frac{1}{p^2}
\right).
\end{equation}
Because $b>0$, the sign of $h_k'(p)$ is the sign of
\begin{equation}
(d-1)p-\bigl((a-b)(k-p)+(d-1)b\bigr),
\end{equation}
which vanishes at the unique point
\begin{equation}
p_*:=\frac{k(a-b)+(d-1)b}{a-b+d-1}.
\end{equation}
Hence $h_k$ decreases on $(0,p_*)$ and increases on $(p_*,1]$. Therefore the minimum of $h_k$ on $(0,1]$ is attained at $p=1$ when $p_*\ge 1$, and at $p=p_*$ when $p_*<1$.
Moreover,
\begin{equation}
p_*\ge 1
\iff
k(a-b)+(d-1)b\ge a-b+d-1
\iff
(k-1)a+(d-k)b\ge d-1,
\end{equation}
that is,
\begin{equation}
p_*\ge 1\iff L_k(a,b)\ge d-1,
\qquad
p_*<1\iff L_k(a,b)< d-1.
\end{equation}
If $L_k(a,b)\ge d-1$, then the minimum is attained at $p=1$ and
\begin{equation}
h_k(1)=a-\frac{(d-1)(k-1)}{(k-1)a+(d-k)b}.
\end{equation}
Thus
\begin{equation}
h_k(1)\ge 0
\iff
 aL_k(a,b)\ge (d-1)(k-1).
\end{equation}
If $L_k(a,b)< d-1$, then the minimum is attained at $p=p_*$, and a direct substitution yields
\begin{equation}
h_k(p_*)=
\frac{k(a-b)^2+d\,b(a-b)+(d-1)(2b-k)}{k(a-b)+(d-1)b}
=
\frac{N_k(a,b)}{k(a-b)+(d-1)b}.
\end{equation}
Since $a\ge b>0$, the denominator is strictly positive, so
\begin{equation}
h_k(p_*)\ge 0
\iff
N_k(a,b)\ge 0.
\end{equation}
This proves the theorem.
\end{proof}

\subsubsection{Complete positivity}
\begin{proposition}[Complete positivity of $\widetilde\Phi_{a,b}^{(d)}$]
\label{prop:tilde-cp}
Let $d\ge3$. Then $\widetilde\Phi_{a,b}^{(d)}$ is completely positive if and
only if
\begin{equation}
b\ge0,\qquad a\ge\sqrt{d-1}.
\end{equation}
\end{proposition}

\begin{proof}
Complete positivity is equivalent to positivity of the Choi matrix
$\widetilde C_{a,b}^{(d)}$.  On the off-diagonal basis vectors $\ket{ij}$,
$i\ne j$, the eigenvalue is $b$.  On the diagonal subspace, the matrix is
$M_{d-1}(a,a,0,1)$.  Lemma~\ref{lem:symmetric-arrowhead} gives
$a\ge0$ and $a^2\ge d-1$.  Hence positivity is equivalent to
$b\ge0$ and $a\ge\sqrt{d-1}$.
\end{proof}

\subsubsection{The endpoint $k=d-1$}
The endpoint case $k=d-1$ admits a particularly simple form.
\begin{proposition}[Criterion for $(d-1)$-positivity of $\widetilde\Phi_{a,b}^{(d)}$]
\label{prop:tilde-endpoints}
Let $d\ge 3$. Then the following hold.
\begin{enumerate}
\item[(i)] If $d=3$, then $\widetilde\Phi_{a,b}^{(3)}$ is $2$-positive if and only if
\begin{equation}
b\ge 0,\qquad a\ge 1,
\end{equation}
and, in addition, either
\begin{equation}
a\le b,
\end{equation}
or
\begin{equation}
a\ge b,\qquad  N_2(a,b)=2(a-b)^2+3b(a-b)+2(2b-2)\ge 0.
\end{equation}
\item[(ii)] If $d\ge 4$, then $\widetilde\Phi_{a,b}^{(d)}$ is $(d-1)$-positive if and only if
\begin{equation}
b\ge 0,\qquad a\ge \sqrt{d-2},\qquad
 a\bigl((d-2)a+b\bigr)\ge (d-1)(d-2).
\end{equation}
\end{enumerate}
\end{proposition}
\begin{proof}
\emph{Case 1: $d=3$.}
Then $d-1=2$. By Proposition~\ref{thm:tilde-general-k}, $2$-positivity is equivalent to
\begin{equation}
b\ge 0,\qquad a\ge 1,
\end{equation}
and, in addition, one of the following holds:
\begin{itemize}
\item $a\le b$;
\item $a\ge b$, $a+b\ge 2$, and $a(a+b)\ge 2$;
\item $a\ge b$, $a+b<2$, and $N_2(a,b)\ge 0$.
\end{itemize}
Because $a\ge 1$, the condition $a+b\ge 2$ already implies $a(a+b)\ge 2$, so the second branch reduces to $a\ge b$ and $a+b\ge 2$.
Now
\begin{equation}
\label{eq:qutrit-N2-identity}
N_2(a,b)=2(a-b)^2+3b(a-b)+2(2b-2)=(a-b)(2a+b-2)+2(a+b-2).
\end{equation}
Hence, if $a\ge b$ and $a+b\ge 2$, both terms on the right-hand side of \eqref{eq:qutrit-N2-identity} are nonnegative, so $N_2(a,b)\ge 0$. Thus the second and third branches combine into the single condition
\begin{equation}
a\ge b,\qquad N_2(a,b)\ge 0,
\end{equation}
which proves \textup{(i)}.

\medskip
\noindent
\emph{Case 2: $d\ge 4$.}
By Proposition~\ref{thm:tilde-general-k}, $(d-1)$-positivity is equivalent to
\begin{equation}
b\ge 0,\qquad a\ge \sqrt{d-2},
\end{equation}
and, in addition, one of the following holds:
\begin{itemize}
\item $a\le b$;
\item $a\ge b$, $L \ge d-1$, and $aL\ge (d-1)(d-2)$;
\item $a\ge b$, $L<d-1$, and $N_{d-1}(a,b)\ge 0$.
\end{itemize}
where $L = L_{d-1}(a,b)=(d-2)a+b$. The first branch already implies
\begin{equation}
a\bigl((d-2)a+b\bigr)\ge (d-1)a^2\ge (d-1)(d-2).
\end{equation}
The second branch is exactly the condition
\begin{equation}
a\bigl((d-2)a+b\bigr)\ge (d-1)(d-2).
\end{equation}
It remains only to exclude the third branch.
If $L<d-1$ and $b\ge 0$, then
\begin{equation}
(d-2)a\le L<d-1,
\qquad\text{hence}\qquad
\sqrt{d-2}\le a<\frac{d-1}{d-2}.
\end{equation}
Substituting $b=L-(d-2)a$ into $N_{d-1}(a,b)$ and differentiating with respect to $L$ gives
\begin{equation}
\frac{d}{dL}N_{d-1}(a,L)=-2L+(d-2)a+2(d-1).
\end{equation}
For $L<d-1$ this derivative is strictly positive, because
\begin{equation}
-2L+(d-2)a+2(d-1)>(d-2)a>0.
\end{equation}
Hence $L\mapsto N_{d-1}(a,L)$ is strictly increasing on $(-\infty,d-1)$, and therefore
\begin{equation}
N_{d-1}(a,L)<N_{d-1}(a,d-1).
\end{equation}
At $L=d-1$ one finds
\begin{equation}
N_{d-1}(a,d-1)=a(d-1)(a-d+2).
\end{equation}
Since $d\ge 4$ and $a<\frac{d-1}{d-2}<d-2$, this quantity is strictly negative. Thus the third branch is impossible, and \textup{(ii)} follows.
\end{proof}

\begin{figure}[t]
\centering
\includegraphics[width=0.6\linewidth]{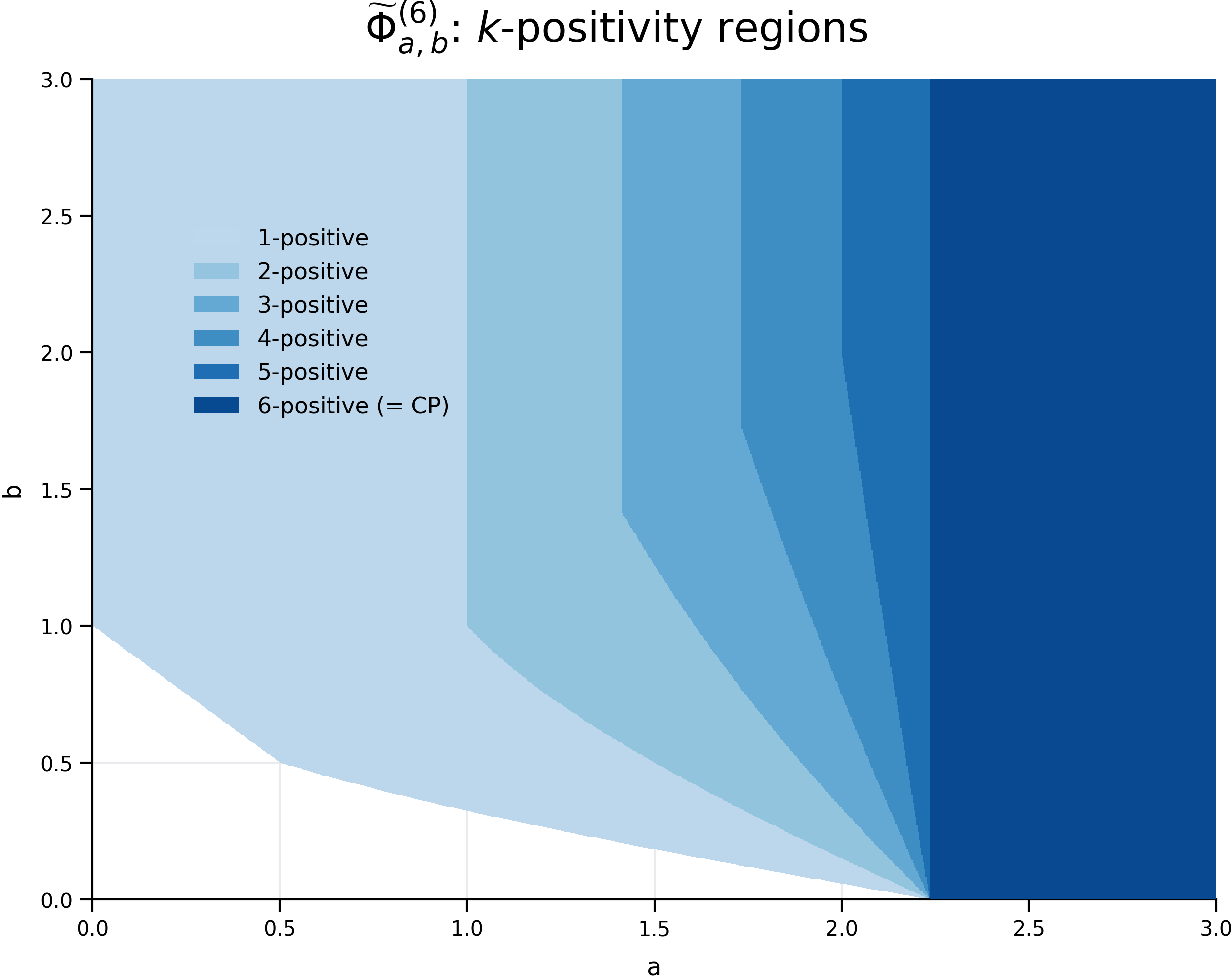}
\caption{Regions of $k$-positivity for $\widetilde \Phi_{a,b}^{(6)}$ in the $(a,b)$-plane, for
$k=1,2,3,4,5,6$ (with $k=6$ corresponding to complete positivity). The figure is shown on the
window $0\le a\le 3$, $0\le b\le 3$.}
\label{fig:tilde-d6-kpositivity}
\end{figure}

\begin{figure}[t]
\centering
\includegraphics[trim={0cm 0cm 0cm 2cm}, clip, width=0.95\linewidth]{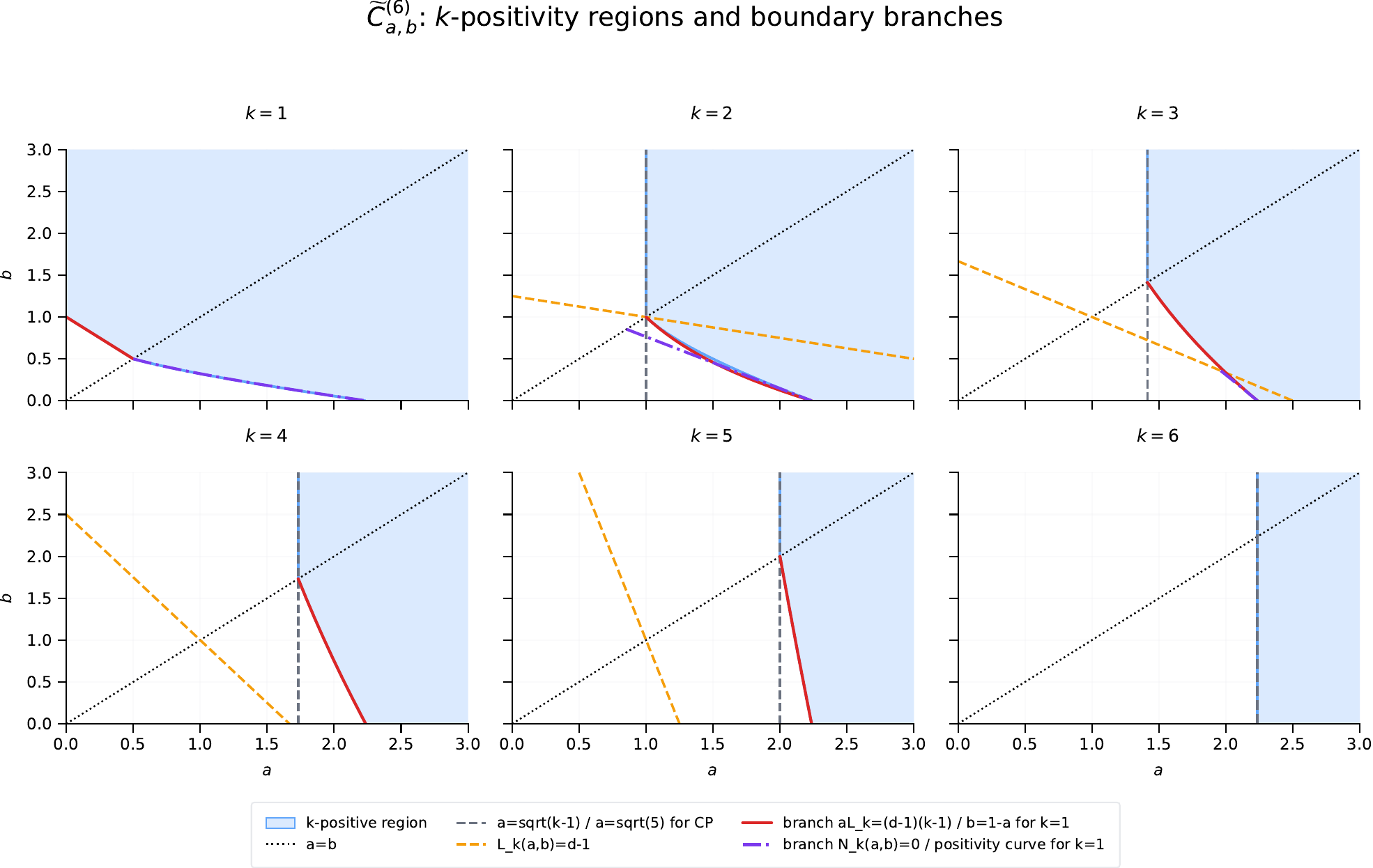}
\caption{For the family $\widetilde \Phi_{a,b}^{(6)}$, the six panels
 show the regions of $k$-positivity for $k=1,2,3,4,5,6$. The shaded
 area is the $k$-positive region. The dotted black line is $a=b$. For
 $2\le k\le 5$, the dashed gray line is $a=\sqrt{k-1}$, the dashed
 orange line is $L_k(a,b)=d-1$, the solid red curve is the branch
 $aL_k(a,b)=(d-1)(k-1)$, and the dash--dot purple curve is the branch
 $N_k(a,b)=0$. For $k=1$, the red and purple curves are the two
 branches of the positivity boundary. For $k=6$, the dashed gray line
 is the complete-positivity boundary $a=\sqrt5$. The plots show the range$0\le a\le 3$, $0\le b\le 3$.}
\label{fig:tilde-d6-kbranches}
\end{figure}

The nesting of the $k$-positivity regions for $d=6$ is illustrated in
Fig.~\ref{fig:tilde-d6-kpositivity}, while
Fig.~\ref{fig:tilde-d6-kbranches} identifies the analytic boundary branches
entering the general criterion.

\subsection{Decomposability}
We now show that, unlike the family $\Phi_{a,b}^{(d)}$, the family $\widetilde\Phi_{a,b}^{(d)}$ is decomposable throughout its positivity region.
\begin{proposition}[Decomposability of $\widetilde\Phi_{a,b}^{(d)}$]
\label{prop:tilde-decomp-full}
Let $d\ge3$, and let $\widetilde\Phi_{a,b}^{(d)}$ be the map
defined by \eqref{eq:Ctilded-def}, with $a,b\ge0$.
Then the following are equivalent:
\begin{enumerate}
\item[(i)] $\widetilde\Phi_{a,b}^{(d)}$ is positive, equivalently $\widetilde C_{a,b}^{(d)}$ is block positive;
\item[(ii)] $\widetilde\Phi_{a,b}^{(d)}$ is decomposable;
\item[(iii)] one of the following two conditions holds:
\begin{equation}
\text{\rm (a)}\quad a\le b,\qquad b\ge 1-a,
\end{equation}
or
\begin{equation}
\text{\rm (b)}\quad a\ge b,\qquad a\bigl(a+(d-2)b\bigr)\ge (d-1)(1-b)^2.
\end{equation}
\end{enumerate}
In particular, $\widetilde\Phi_{a,b}^{(d)}$ is decomposable throughout its positivity region.
\end{proposition}
\begin{proof}
The equivalence \textup{(i)}$\Leftrightarrow$\textup{(iii)} is exactly Proposition~\ref{prop:common-positivity}. Thus it remains only to prove \textup{(iii)}$\Rightarrow$\textup{(ii)}.
Recall that $\widetilde\Phi_{a,b}^{(d)}$ is decomposable if its Choi matrix can be written as
$\widetilde C_{a,b}^{(d)}=C_1+C_2^\Gamma$, with $C_1,C_2\ge 0$. 

\medskip
\noindent
\emph{Case 1: $a\le b$ and $b\ge 1-a$.}
Define
\begin{equation}
C_1=a\sum_{i,j=1}^d \ket{ii}\!\bra{jj},
\end{equation}
and
\begin{equation}
C_2=
b\sum_{i\neq j}\ket{ij}\!\bra{ij}
+(1-a)\sum_{j=2}^d\bigl(\ket{1j}\!\bra{j1}+\ket{j1}\!\bra{1j}\bigr)
-a\sum_{\substack{i,j=2\\ i\neq j}}^d \ket{ij}\!\bra{ji}.
\end{equation}
Using $\bigl(\ket{ij}\!\bra{kl}\bigr)^\Gamma=\ket{il}\!\bra{kj}$, we
obtain
\begin{equation}
C_2^\Gamma=
b\sum_{i\neq j}\ket{ij}\!\bra{ij}
+(1-a)\sum_{j=2}^d\bigl(\ket{11}\!\bra{jj}+\ket{jj}\!\bra{11}\bigr)
-a\sum_{\substack{i,j=2\\ i\neq j}}^d \ket{ii}\!\bra{jj}.
\end{equation}
Hence $C_1+C_2^\Gamma=\widetilde C_{a,b}^{(d)}$.
Now
\begin{equation}
C_1=a\left(\sum_{i=1}^d \ket{ii}\right)\left(\sum_{j=1}^d \bra{jj}\right)\ge 0.
\end{equation}
Moreover, $C_2$ is block diagonal with respect to the decomposition into the subspaces
\begin{equation}
\operatorname{span}\{\ket{1j},\ket{j1}\},\qquad j=2,\dots,d,
\end{equation}
and
\begin{equation}
\operatorname{span}\{\ket{ij},\ket{ji}\},\qquad 2\le i<j\le d.
\end{equation}
Positivity of the two types of block
\begin{equation}
\begin{pmatrix} b & 1-a\\ 1-a & b \end{pmatrix} \ge 0
\quad \text{and} \quad
\begin{pmatrix} b & -a\\ -a & b 
\end{pmatrix} \ge 0
\end{equation}
requires $b \ge |1-a|$ and $b \ge a$ respectively, which are both true in this case.
Hence $C_2\ge 0$, so $\widetilde\Phi_{a,b}^{(d)}$ is decomposable.

\medskip
\noindent
\emph{Case 2: $a\ge b$ and $a\bigl(a+(d-2)b\bigr)\ge (d-1)(1-b)^2$.}
Define
\begin{equation}
C_1=
a\sum_{i=1}^d \ket{ii}\!\bra{ii}
+(1-b)\sum_{j=2}^d\bigl(\ket{11}\!\bra{jj}+\ket{jj}\!\bra{11}\bigr)
+b\sum_{\substack{i,j=2\\ i\neq j}}^d \ket{ii}\!\bra{jj},
\end{equation}
and
\begin{equation}
C_2=
b\sum_{i\neq j}\ket{ij}\!\bra{ij}
+b\sum_{j=2}^d\bigl(\ket{1j}\!\bra{j1}+\ket{j1}\!\bra{1j}\bigr)
-b\sum_{\substack{i,j=2\\ i\neq j}}^d \ket{ij}\!\bra{ji}.
\end{equation}
Then
\begin{equation}
C_2^\Gamma=
b\sum_{i\neq j}\ket{ij}\!\bra{ij}
+b\sum_{j=2}^d\bigl(\ket{11}\!\bra{jj}+\ket{jj}\!\bra{11}\bigr)
-b\sum_{\substack{i,j=2\\ i\neq j}}^d \ket{ii}\!\bra{jj},
\end{equation}
so again $C_1+C_2^\Gamma=\widetilde C_{a,b}^{(d)}$.
As before, $C_2$ is block diagonal on the same two-dimensional subspaces. On $\operatorname{span}\{\ket{1j},\ket{j1}\}$ its matrix is
\begin{equation}
\begin{pmatrix} b & b\\ b & b \end{pmatrix}\ge 0,
\end{equation}
and on $\operatorname{span}\{\ket{ij},\ket{ji}\}$ with $i,j\ge 2$ it is
\begin{equation}
\begin{pmatrix} b & -b\\ -b & b \end{pmatrix}\ge 0.
\end{equation}
Hence $C_2\ge 0$.
It remains only to check $C_1\ge 0$.
The operator $C_1$ acts on the diagonal subspace
\begin{equation}
\mathcal D:=\operatorname{span}\{\ket{11},\ket{22},\dots,\ket{dd}\}.
\end{equation}
In the ordered basis $\ket{11},\ket{22},\dots,\ket{dd}$, its matrix is
\begin{equation}
M_1=
\begin{pmatrix}
 a & 1-b & \cdots & 1-b\\
 1-b & a & \cdots & b\\
 \vdots & \vdots & \ddots & \vdots\\
 1-b & b & \cdots & a
\end{pmatrix}.
\end{equation}
This is $M_{d-1}(a,a,b,1-b)$.  By
Lemma~\ref{lem:symmetric-arrowhead}, $C_1\ge0$ if and only if
\begin{equation}
a-b\ge0,\qquad
a\bigl(a+(d-2)b\bigr)\ge(d-1)(1-b)^2,
\end{equation}
with the remaining sign conditions automatic from $a\ge b\ge0$.  These are
exactly the assumptions in Case~2.
Thus in both cases we have written
\begin{equation}
\widetilde C_{a,b}^{(d)}=C_1+C_2^\Gamma
\qquad\text{with}\qquad C_1,C_2\ge 0,
\end{equation}
so $\widetilde\Phi_{a,b}^{(d)}$ is decomposable. Since every decomposable map is positive, \textup{(ii)}$\Rightarrow$\textup{(i)} is automatic, and the proof is complete.
\end{proof}

\section{Interpolating families}
\label{sec:interpolating}
Finally, we analyze the interpolating family $\Phi_{a,b}^{(d,r)}$ ($d\ge4$, $2\le r\le d-2$), which includes both the contrasting behaviors of the two principal families.
We first verify that the ordinary positivity region remains identical and independent of $r$ (Proposition~\ref{prop:Cabdr-positivity}).
For higher positivity ($k\ge2$), the Choi-type legs enforce the threshold $b\ge1$, while the remaining $k$-positivity hierarchy is inherited entirely from an embedded $(r+1)$-dimensional star-shaped block $\widetilde\Phi_{a,b}^{(r+1)}$, causing all levels $k\ge r+1$ to collapse to complete positivity (Proposition~\ref{prop:Cabdr-kpos}).
By adding a star block to the decomposable ansatz and matching it to a generalized two-parameter PPT state, we then obtain the exact decomposability boundary $b_{\mathrm{dec}}^{(d,r)}(a)$ (Proposition~\ref{prop:Cabdr-exact-decomp}).
This boundary reveals an interesting symmetry under exchanging the numbers of Choi-type and star-shaped legs, even though the corresponding higher-positivity cones differ.

\subsection{Positivity}
\begin{proposition}[Positivity of the interpolating family $\Phi_{a,b}^{(d,r)}$]
\label{prop:Cabdr-positivity}
Let $d\ge4$, let $r\in\{2,\dots,d-2\}$, and let
$\Phi_{a,b}^{(d,r)}$ be the map defined by \eqref{eq:Cabdr-def}.  Then
$\Phi_{a,b}^{(d,r)}$ is positive, equivalently $C_{a,b}^{(d,r)}$ is block
positive, if and only
if $b\ge 0$ and one of the following holds:
\begin{equation}
\text{\rm (a)}\quad a\le b,\qquad a\ge 0,\qquad b\ge 1-a,
\end{equation}
or
\begin{equation}
\text{\rm (b)}\quad a\ge b,\qquad
a^2+(d-2)ab\ge (d-1)(1-b)^2.
\end{equation}
In particular, the positivity region is independent of $r$.
\end{proposition}

\begin{proof}
Let $\ket{x}=(x_1,\dots,x_d)$ and $\ket{y}=(y_1,\dots,y_d)$ be unit
vectors, and put
\begin{equation}
\mu_i:=|x_i|\,|y_i|,\qquad i=1,\dots,d .
\end{equation}
Then $\mu_i\ge 0$ and $\sum_{i=1}^d
\mu_i\le1$.  The diagonal part of the
product-vector expectation equals
\begin{equation}
 b+(a-b)\sum_{i=1}^d 
\mu_i^2 .
\end{equation}
Each off-diagonal coupling attached to the first index, independently of
whether it is of Choi type or of star type, is bounded below by
$-2 \mu_1 \mu_i$.  The phases of $x$ and $y$ can be chosen so that all these
bounds are attained simultaneously.  Hence the common lower envelope is
\begin{equation}
Q(\mu)=b+(a-b)\sum_{i=1}^d 
\mu_i^2-2
\mu_1\sum_{i=2}^d 
\mu_i,
\end{equation}
with $\mu_i\ge0$ and $\sum_{i=1}^d \mu_i\le1$. This is precisely the minimization problem solved in
Proposition~\ref{prop:common-positivity}.  Therefore the same two
alternatives give necessary and sufficient conditions for block
positivity.  In particular, the positivity region is independent of
$r$.
\end{proof}

\subsection{Higher positivity}
\begin{proposition}[Reduction of $k$-positivity for $\Phi_{a,b}^{(d,r)}$]
\label{prop:Cabdr-kpos}
Let $d\ge4$, let $r\in\{2,\dots,d-2\}$, and let
$\Phi_{a,b}^{(d,r)}$ be the map defined by \eqref{eq:Cabdr-def}.  Fix
$2\le k\le d-1$, and set
\begin{equation}
\ell:=\min\{k,r+1\}.
\end{equation}
Then $\Phi_{a,b}^{(d,r)}$ is $k$-positive if and only if $b\ge 1$,
and, in addition, the map $\widetilde\Phi_{a,b}^{(r+1)}$ is
$\ell$-positive. 

Equivalently:
\begin{enumerate}
\item[(a)] if $2\le k\le r$, then $\Phi_{a,b}^{(d,r)}$ is $k$-positive if and only if
\begin{equation}
b\ge 1,\qquad a\ge \sqrt{k-1},
\end{equation}
and, in addition, either
\begin{equation}
a\le b,
\end{equation}
or $a>b$ and
\begin{equation}
a\bigl((k-1)a+(r+1-k)b\bigr)\ge r(k-1),
\end{equation}

\item[(b)] if $r+1\le k\le d-1$, then $\Phi_{a,b}^{(d,r)}$ is $k$-positive if and only if
\begin{equation}
b\ge 1,\qquad a\ge \sqrt r.
\end{equation}
\end{enumerate}
\end{proposition}

\begin{proof}
Recall from \eqref{eq:Cabdr-def} that the indices carrying star-shaped
couplings form the set $E$ below, while the remaining indices in $I$ carry
Choi-type couplings.  Let
\begin{equation}
E:=\{1,d-r+1,\dots,d\}\subseteq \{1,\dots,d\},
\qquad |E|=r+1,
\end{equation}
and write
\begin{equation}
I:=\{2,\dots,d-r\}.
\end{equation}
Define the operator $Y_{a,b}^{(d,r)}$ on $\mathbb C^d\otimes\mathbb C^d$ by
\begin{equation}
Y_{a,b}^{(d,r)}
=
a\sum_{i\in E}\ket{ii}\!\bra{ii}
+
b\sum_{\substack{i,j\in E\\ i\neq j}}\ket{ij}\!\bra{ij}
+
\sum_{j\in E\setminus\{1\}}
\bigl(\ket{11}\!\bra{jj}+\ket{jj}\!\bra{11}\bigr).
\end{equation}
After the obvious relabeling of the indices in $E$, the restriction of
$Y_{a,b}^{(d,r)}$ to $E\otimes E$ is exactly $\widetilde C_{a,b}^{(r+1)}$,
and $Y_{a,b}^{(d,r)}$ vanishes on the orthogonal complement of $E\otimes E$.

Now set
\begin{equation}
Z_{a,b}^{(d,r)}:=C_{a,b}^{(d,r)}-Y_{a,b}^{(d,r)}.
\end{equation}
A direct inspection shows that $Z_{a,b}^{(d,r)}$ is block diagonal in the
standard basis. More precisely:
\begin{itemize}
\item on each two-dimensional subspace
\begin{equation}
\operatorname{span}\{\ket{1i},\ket{i1}\},
\qquad i\in I,
\end{equation}
the matrix of $Z_{a,b}^{(d,r)}$ is
\begin{equation}
\begin{pmatrix}
b & 1\\
1 & b
\end{pmatrix};
\end{equation}
\item on each one-dimensional subspace $\operatorname{span}\{\ket{ii}\}$,
with $i\in I$, the eigenvalue is $a$;
\item on every remaining basis vector $\ket{ij}$ not contained in $E\otimes E$
and not of the form $\ket{1i}$ or $\ket{i1}$ with $i\in I$, the eigenvalue is $b$.
\end{itemize}
Hence
\begin{equation}
Z_{a,b}^{(d,r)}\ge 0
\quad\Longleftrightarrow\quad
a\ge 0,\qquad b\ge 1.
\end{equation}
In particular, whenever $b\ge 1$ and $\widetilde\Phi_{a,b}^{(r+1)}$ is
$\ell$-positive, the operator $Z_{a,b}^{(d,r)}$ is positive semidefinite,
hence corresponds to a completely positive map.

We now prove the two implications.

\medskip
\noindent
\emph{Necessity.}
Assume that $\Phi_{a,b}^{(d,r)}$ is $k$-positive.

First, since $k\ge 2$ and $I\neq\varnothing$, for any $i\in I$ the vector
\begin{equation}
\ket{\psi_i }:=\frac{\ket{1i}-\ket{i1}}{\sqrt2}
\end{equation}
has Schmidt rank $2\le k$. Therefore
\begin{equation}
0\le \langle \psi_i | C_{a,b}^{(d,r)} | \psi_i\rangle = b-1,
\end{equation}
so $b\ge 1$.

Next we consider the embedded $E\otimes E$ sector.
If $k\le r+1$, then every vector in $E\otimes E$ of Schmidt rank at most $k$
is also a Schmidt-rank-$\le k$ vector in the full space. Since
$C_{a,b}^{(d,r)}$ and $Y_{a,b}^{(d,r)}$ coincide on $E\otimes E$, it follows
that $\widetilde\Phi_{a,b}^{(r+1)}$ is $k$-positive, i.e. $\ell$-positive.

If $k\ge r+1$, then every vector in $E\otimes E$ has Schmidt rank at most
$r+1\le k$. Hence
\begin{equation}
\langle \psi | Y_{a,b}^{(d,r)} |\psi\rangle
=
\langle \psi| C_{a,b}^{(d,r)} |\psi\rangle
\ge 0
\qquad\text{for all }\psi\in E\otimes E.
\end{equation}
Therefore $Y_{a,b}^{(d,r)}|_{E\otimes E}\ge 0$, which means precisely that
$\widetilde C_{a,b}^{(r+1)}\ge 0$, i.e. $\widetilde\Phi_{a,b}^{(r+1)}$ is
completely positive. Since in this regime $\ell=r+1$, this is exactly
$\ell$-positivity.

Thus $b\ge 1$ and $\widetilde\Phi_{a,b}^{(r+1)}$ is $\ell$-positive.

\medskip
\noindent
\emph{Sufficiency.}
Assume now that
\begin{equation}
b\ge 1
\qquad\text{and}\qquad
\widetilde\Phi_{a,b}^{(r+1)}\ \text{is }\ell\text{-positive}.
\end{equation}
We distinguish two cases.

If $k\le r$, then $\ell=k$, so $Y_{a,b}^{(d,r)}$ is $k$-positive.
Since $b\ge 1$ and $\ell$-positivity of $\widetilde\Phi_{a,b}^{(r+1)}$
implies in particular $a\ge \sqrt{k-1}>0$, we have $Z_{a,b}^{(d,r)}\ge 0$.
Hence $Z_{a,b}^{(d,r)}$ is completely positive, and therefore
\begin{equation}
C_{a,b}^{(d,r)} = Y_{a,b}^{(d,r)} + Z_{a,b}^{(d,r)}
\end{equation}
is $k$-positive.

If $k\ge r+1$, then $\ell=r+1$, so $\widetilde\Phi_{a,b}^{(r+1)}$ is
completely positive, equivalently $Y_{a,b}^{(d,r)}\ge 0$.
Again $Z_{a,b}^{(d,r)}\ge 0$, so
\begin{equation}
C_{a,b}^{(d,r)}=Y_{a,b}^{(d,r)}+Z_{a,b}^{(d,r)}\ge 0.
\end{equation}
Hence $\Phi_{a,b}^{(d,r)}$ is completely positive, and therefore
$k$-positive.

This proves the equivalence.

Finally, the explicit inequalities stated in \textup{(a)} and \textup{(b)}
are exactly the corresponding $\ell$-positivity conditions for
$\widetilde\Phi_{a,b}^{(r+1)}$, namely Proposition~\ref{thm:tilde-general-k}
for $2\le \ell\le r$ and Proposition~\ref{prop:tilde-cp} for $\ell=r+1$.
\end{proof}

\begin{remark}
Proposition~\ref{prop:Cabdr-kpos} shows that the interpolating family
$\Phi_{a,b}^{(d,r)}$ separates the two mechanisms already present in the
extreme cases. The Choi-type couplings $\ket{1i}\!\bra{i1}+\ket{i1}\!\bra{1i}$
for $i=2,\dots,d-r$ force the universal threshold $b\ge 1$, while the
higher-positivity structure is entirely governed by the embedded
$(r+1)$-dimensional family $\widetilde \Phi _{a,b}^{(r+1)}$. In particular,
for $k\ge r+1$ one has
\begin{equation}
(r+1)\mathrm{P}=\cdots=(d-1)\mathrm{P}=\mathrm{CP}
\end{equation}
within the family $\Phi _{a,b}^{(d,r)}$.
\end{remark}

\subsection{Candidate boundary and decomposable side}
The parameter $r$ changes the higher-positivity hierarchy, and the boundary
construction for $\Phi_{a,b}^{(d)}$ can be refined to give an exact
boundary between decomposable and indecomposable maps for the interpolating
family as well.  The refinement consists of adding, in the decomposable
ansatz, a second coherence on the star block.  This makes the decomposable
construction match the natural PPT test.

For later use, set
\begin{equation}
I:=\{2,\ldots,d-r\},
\qquad
J:=\{d-r+1,\ldots,d\},
\qquad
n:=|I|=d-r-1.
\end{equation}
For $d\ge4$, $r\in\{2,\ldots,d-2\}$, and $c\in[0,1]$, define
\begin{equation}
F_{d,r,a}(c)
:=
a-\frac{n c^2}{a+(n-1)(1-c)}
 -\frac{r c^2}{a+(r-1)(1-c)}.
\label{eq:F-interp}
\end{equation}
Equivalently, after multiplication by the positive denominators, the same
boundary is described by the cubic polynomial
\begin{align}
G_{d,r,a}(c)
&:=a\bigl(a+(n-1)(1-c)\bigr)\bigl(a+(r-1)(1-c)\bigr)
\nonumber\\
&\quad
-nc^2\bigl(a+(r-1)(1-c)\bigr)
-rc^2\bigl(a+(n-1)(1-c)\bigr).
\label{eq:G-interp}
\end{align}
Thus $F_{d,r,a}(c)\ge0$ is equivalent to $G_{d,r,a}(c)\ge0$.

\begin{lemma}
\label{lem:interp-F-monotone}
For fixed $d,r,a$ with $d\ge4$, $2\le r\le d-2$, and $a>0$, the function
$c\mapsto F_{d,r,a}(c)$ is strictly decreasing on $[0,1]$.  Moreover
\begin{equation}
F_{d,r,a}(0)=a,
\qquad
F_{d,r,a}(1)=a-\frac{d-1}{a}.
\end{equation}
Consequently, for $a\in(0,\sqrt{d-1}]$ there is a unique
$c_{d,r}(a)\in[0,1]$ such that
\begin{equation}
F_{d,r,a}(c)\ge0
\qquad\Longleftrightarrow\qquad
0\le c\le c_{d,r}(a).
\end{equation}
\end{lemma}
\begin{proof}
For every integer $m\ge1$, the function
\begin{equation}
 c\longmapsto \frac{c^2}{a+(m-1)(1-c)}
\end{equation}
is increasing on $[0,1]$: its denominator is positive and its derivative is
\begin{equation}
\frac{c\bigl(2(a+m-1)-(m-1)c\bigr)}{\bigl(a+(m-1)(1-c)\bigr)^2}\ge0,
\end{equation}
with strict positivity for $c>0$.  Since $F_{d,r,a}$ is $a$ minus a positive
linear combination of two such functions, it is strictly decreasing.  The
endpoint values follow immediately from $n+r=d-1$.
\end{proof}

Define
\begin{equation}
 b_{\rm dec}^{(d,r)}(a):=
 \begin{cases}
 1-\dfrac{a}{\sqrt2},&0\le a\le 2-\sqrt2,\\[3mm]
 1-c_{d,r}(a),&2-\sqrt2\le a\le\sqrt{d-1},\\[2mm]
 0,&a\ge\sqrt{d-1}.
 \end{cases}
\label{eq:bdec-interp}
\end{equation}

\begin{proposition}[Decomposable side for the interpolating family]
\label{prop:Cabdr-improved-decomp}
Let $d\ge4$, $r\in\{2,\ldots,d-2\}$, and assume that $\Phi_{a,b}^{(d,r)}$ is positive.  If
\begin{equation}
 b\ge b_{\rm dec}^{(d,r)}(a),
\end{equation}
then $\Phi_{a,b}^{(d,r)}$ is decomposable.
\end{proposition}
\begin{proof}
As before, it is enough to consider $0\le b\le1$, because for $b\ge1$ one
can subtract the positive diagonal operator
$(b-1)\sum_{i\ne j}\ket{ij}\bra{ij}$.  If $a=0$, positivity forces
$b\ge1$.  After the preceding reduction, only $(a,b)=(0,1)$ remains, and it is
a limit of the decomposable points below.  Closedness of the decomposable cone
therefore gives decomposability at this endpoint.  We may assume $a>0$.  Put
\begin{equation}
c:=1-b.
\end{equation}
We construct
\begin{equation}
C_{a,b}^{(d,r)}=P+Q^\Gamma,
\qquad
P,Q\ge0.
\end{equation}
The operator $Q$ has three nonzero parts.  On
\begin{equation}
\mathcal D_I:=\operatorname{span}\{\ket{11}\}\oplus
\operatorname{span}\{\ket{ii}:i\in I\},
\end{equation}
let
\begin{equation}
Q_D
=u\ket{11}\bra{11}
+a\sum_{i\in I}\ket{ii}\bra{ii}
+c\sum_{i\in I}\bigl(\ket{11}\bra{ii}+\ket{ii}\bra{11}\bigr)
+w\sum_{\substack{i,k\in I\\ i\ne k}}\ket{ii}\bra{kk}.
\end{equation}
On the star legs, let
\begin{equation}
Q_S=b\sum_{j\in J}(\ket{1j}+\ket{j1})(\bra{1j}+\bra{j1}).
\end{equation}
Finally, add the star-leaf block
\begin{equation}
Q_J=s\sum_{\substack{j,k\in J\\ j<k}}
(\ket{jk}-\ket{kj})(\bra{jk}-\bra{kj}).
\end{equation}
Set
\begin{equation}
Q:=Q_D+Q_S+Q_J,
\qquad
P:=C_{a,b}^{(d,r)}-Q^\Gamma.
\end{equation}

The blocks $Q_S$ and $Q_J$ are positive if $s\ge0$.  The block $Q_D$ is $M_n(u,a,w,c)$.  By
Lemma~\ref{lem:symmetric-arrowhead}, $Q_D\ge0$ if and only if
\begin{equation}
a-w\ge0,\qquad u\ge0,\qquad a+(n-1)w\ge0,
\end{equation}
and
\begin{equation}
u\bigl(a+(n-1)w\bigr)\ge nc^2.
\label{eq:interp-QD-cond}
\end{equation}
For the choices below the denominator is positive, so this is equivalently
\begin{equation}
u\ge\frac{nc^2}{a+(n-1)w}.
\end{equation}

We next inspect $P$.  The Choi-type blocks with $i\in I$ become
\begin{equation}
\begin{pmatrix}b&b\\ b&b\end{pmatrix} \ge 0.
\end{equation}
For pairs $i<k$ in $I$, the corresponding block is
\begin{equation}
\begin{pmatrix}b&-w\\ -w&b\end{pmatrix},
\end{equation}
which gives $\lvert w\rvert\le b$.  For pairs $j<k$ in $J$, the
partial transpose of $Q_J$ subtracts $s$ from the diagonal entries on
$\ket{jk}$ and $\ket{kj}$; hence we need $0\le s\le b$. It remains to
check the star diagonal block of $P$, supported on
\begin{equation}
\operatorname{span}\{\ket{11}\}\oplus
\operatorname{span}\{\ket{jj}:j\in J\}.
\end{equation}
In the ordered basis $\ket{11},\ket{jj}$, $j\in J$, this block is
\begin{equation}
\begin{pmatrix}
 a-u&c&c&\cdots&c\\
 c&a&s&\cdots&s\\
 c&s&a&\cdots&s\\
 \vdots&\vdots&\vdots&\ddots&\vdots\\
 c&s&s&\cdots&a
\end{pmatrix}.
\end{equation}
This block is $M_r(a-u,a,s,c)$.  Lemma~\ref{lem:symmetric-arrowhead}
gives
\begin{equation}
a-s\ge0,\qquad a-u\ge0,\qquad a+(r-1)s\ge0,
\end{equation}
and
\begin{equation}
(a-u)\bigl(a+(r-1)s\bigr)\ge rc^2.
\label{eq:interp-star-cond}
\end{equation}
For the choices below, $a+(r-1)s>0$ is immediate; the determinant inequality
then implies $a-u\ge0$, while $a-s\ge0$ is checked directly.
We now choose $w$ and $s$.

\medskip
\noindent
\emph{Case 1: $b\ge a$.}
Choose
\begin{equation}
 w=a,
 \qquad
 s=a,
 \qquad
 u=\frac{c^2}{a}.
\end{equation}
Then all constraints above are satisfied except possibly the Schur complement
in \eqref{eq:interp-star-cond}, which becomes
\begin{equation}
\left(a-\frac{c^2}{a}\right)ra\ge r c^2.
\end{equation}
This is equivalent to $a^2\ge2c^2$, i.e.
\begin{equation}
 b\ge1-\frac{a}{\sqrt2}.
\end{equation}

\medskip
\noindent
\emph{Case 2: $b\le a$.}
Choose
\begin{equation}
 w=b,
 \qquad
 s=b,
 \qquad
 u=\frac{n c^2}{a+(n-1)b}.
\end{equation}
Then all constraints except the Schur complement in \eqref{eq:interp-star-cond}
are automatic.  The remaining condition is
\begin{equation}
\left(a-\frac{n c^2}{a+(n-1)b}\right) \bigl(a+(r-1)b\bigr)
\ge r c^2,
\end{equation}
which is equivalent to
\begin{equation}
F_{d,r,a}(c)\ge0.
\end{equation}
Lemma~\ref{lem:interp-F-monotone} now identifies the boundary.  If
$0\le a\le2-\sqrt2$, then $b\ge1-a/\sqrt2$ implies $b\ge a$ and Case~1
applies.  If $2-\sqrt2\le a\le\sqrt{d-1}$, then
$b\ge1-c_{d,r}(a)$ implies $F_{d,r,a}(1-b)\ge0$; hence Case~2 applies when
$b\le a$, and Case~1 applies when $b\ge a$.  Finally, if
$a\ge\sqrt{d-1}$, then $F_{d,r,a}(1)\ge0$, and by monotonicity Case~2 works
for all $0\le b\le1$.
\end{proof}

\subsection{PPT detectors}
\subsubsection{Embedded qutrit detection}
\begin{proposition}[Embedded qutrit PPT detection]
\label{prop:Cabdr-embedded-qutrit-test}
Choose $i_0\in I$ and $j_0\in J$, and let $V_{i_0,j_0}:\mathbb C^3\to\mathbb C^d$
map $\ket1,\ket2,\ket3$ to $\ket1,\ket{i_0},\ket{j_0}$, respectively.  Then
\begin{equation}
(V_{i_0,j_0}^{\ast}\otimes V_{i_0,j_0}^{\ast})C_{a,b}^{(d,r)}
(V_{i_0,j_0}\otimes V_{i_0,j_0})=C_{a,b}^{(3)}.
\end{equation}
Consequently the embedded operator
\begin{equation}
(V_{i_0,j_0}\otimes V_{i_0,j_0})R_{x,y}^{(3)}
(V_{i_0,j_0}^{\ast}\otimes V_{i_0,j_0}^{\ast})
\end{equation}
is PPT and has expectation
\begin{equation}
a(1+x^2)-2(1-b)x+ay^2-2(1-b)y.
\end{equation}
Thus every positive $\Phi_{a,b}^{(d,r)}$ with $a>0$ and
$b<1-a/\sqrt2$ is indecomposable.
\end{proposition}
\begin{proof}
The index $i_0$ supplies a Choi-type coupling and $j_0$ a star-type coupling,
which proves the compression identity.  The real coordinate embedding
preserves the PPT property.  Minimization at $x=y=(1-b)/a$ gives
$a-2(1-b)^2/a$, which is negative exactly in the stated region.
\end{proof}
\begin{remark}[Atomicity on the linear branch]
\label{rem:Cabdr-atomic-linear}
The embedded qutrit operator in
Proposition~\ref{prop:Cabdr-embedded-qutrit-test} is obtained from $R_{x,y}^{(3)}$ by a real local isometry.  
Therefore using the same argument as in Proposition~\ref{prop:exact-atomicity}, we can deduce that,  for $0<a\le2-\sqrt2$, atomicity and indecomposability coincide within the interpolating family.
\end{remark}

\subsubsection{Full interpolating detection}
\begin{proposition}[Full interpolating PPT detection]

\label{prop:Cabdr-PPT-candidate}
With $I,J,n,r$ as above, the operators $R_{x,y}^{(d,r)}$ defined below are
PPT for every $x,y>0$.  If $a>0$ and $0\le b<1$, then
\begin{equation}
\inf_{x,y>0}\Tr\!\left(C_{a,b}^{(d,r)}R_{x,y}^{(d,r)}\right)
=F_{d,r,a}(1-b).
\end{equation}
Consequently, every block-positive $C_{a,b}^{(d,r)}$ satisfying
$F_{d,r,a}(1-b)<0$ is indecomposable.
\end{proposition}
\begin{proof}
Use the PPT operator
\begin{align}
R_{x,y}^{(d,r)}
&=\left(\ket{11}-x\sum_{j\in J}\ket{jj}\right)
\left(\bra{11}-x\sum_{j\in J}\bra{jj}\right)
+x\sum_{j\in J}\bigl(\ket{1j}\bra{1j}+\ket{j1}\bra{j1}\bigr)
\nonumber\\
&\quad+x^2\sum_{\substack{j,k\in J\\j<k}}
(\ket{jk}+\ket{kj})(\bra{jk}+\bra{kj})
+y\sum_{i\in I}(\ket{1i}-\ket{i1})(\bra{1i}-\bra{i1})
\nonumber\\
&\quad+y^2\sum_{i\in I}\ket{ii}\bra{ii}
+y^2\sum_{\substack{i,k\in I\\i<k}}
(\ket{ik}+\ket{ki})(\bra{ik}+\bra{ki}).
\end{align}
Positivity is immediate from the displayed rank-one decomposition.  To verify
the PPT property, set
\begin{equation}
\ket{\Omega_I}:=\sum_{i\in I}\ket{ii},
\qquad
\ket{\Omega_J}:=\sum_{j\in J}\ket{jj}.
\end{equation}
A direct partial transposition gives
\begin{align}
\bigl(R_{x,y}^{(d,r)}\bigr)^\Gamma
&=\bigl(\ket{11}-y\ket{\Omega_I}\bigr)
  \bigl(\bra{11}-y\bra{\Omega_I}\bigr)
\nonumber\\
&\quad
+y\sum_{i\in I}\bigl(\ket{1i}\bra{1i}+\ket{i1}\bra{i1}\bigr)
+y^2\sum_{\substack{i,k\in I\\ i<k}}
 \bigl(\ket{ik}\bra{ik}+\ket{ki}\bra{ki}\bigr)
\nonumber\\
&\quad
+x\sum_{j\in J}(\ket{1j}-\ket{j1})(\bra{1j}-\bra{j1})
+x^2\ket{\Omega_J}\bra{\Omega_J}
\nonumber\\
&\quad
+x^2\sum_{\substack{j,k\in J\\ j<k}}
 (\ket{jk}+\ket{kj})(\bra{jk}+\bra{kj}).
\label{eq:interp-PPT-decomposition}
\end{align}
Every term on the right-hand side is positive semidefinite; hence
$R_{x,y}^{(d,r)}$ is PPT.  Its expectation value is
\begin{align}
&a+r\bigl(a+(r-1)b\bigr)x^2-2r(1-b)x
+n\bigl(a+(n-1)b\bigr)y^2-2n(1-b)y.
\end{align}
Under the assumptions $a>0$ and $0\le b<1$, both quadratic
coefficients are positive and the stationary point lies in the domain
$x,y>0$.  Minimizing therefore gives
\begin{equation}
a-\frac{r(1-b)^2}{a+(r-1)b}-\frac{n(1-b)^2}{a+(n-1)b}
=F_{d,r,a}(1-b).
\end{equation}
Thus a negative value of $F_{d,r,a}(1-b)$ gives a PPT state with negative
expectation value.
\end{proof}

\subsection{Exact decomposability boundary}
\begin{proposition}[Exact decomposability boundary for the interpolating family]
\label{prop:Cabdr-exact-decomp}
Let $d\ge4$, $r\in\{2,\ldots,d-2\}$, and assume that $\Phi_{a,b}^{(d,r)}$ is positive.  Then
\begin{equation}
\Phi_{a,b}^{(d,r)}\text{ is decomposable}
\quad\Longleftrightarrow\quad
b\ge b_{\rm dec}^{(d,r)}(a).
\end{equation}
Equivalently, $\Phi_{a,b}^{(d,r)}$ is indecomposable if and only if
$b<b_{\rm dec}^{(d,r)}(a)$.
\end{proposition}
\begin{proof}
Sufficiency follows from Proposition~\ref{prop:Cabdr-improved-decomp}.  If
$0<a\le2-\sqrt2$ and $b<1-a/\sqrt2$, indecomposability follows from
Proposition~\ref{prop:Cabdr-embedded-qutrit-test}.  If
$2-\sqrt2\le a\le\sqrt{d-1}$ and $b<1-c_{d,r}(a)$, then
$1-b>c_{d,r}(a)$.  Since $F_{d,r,a}$ is strictly decreasing and vanishes at
$c_{d,r}(a)$, one has $F_{d,r,a}(1-b)<0$; the full interpolating PPT test,
Proposition~\ref{prop:Cabdr-PPT-candidate}, then proves indecomposability.
The case $a=0$ is vacuous below the boundary, and for
$a\ge\sqrt{d-1}$ the boundary is zero.  This proves the exact characterization.
\end{proof}

\begin{figure}[htb]
  \centering
\includegraphics[width=.8\linewidth]{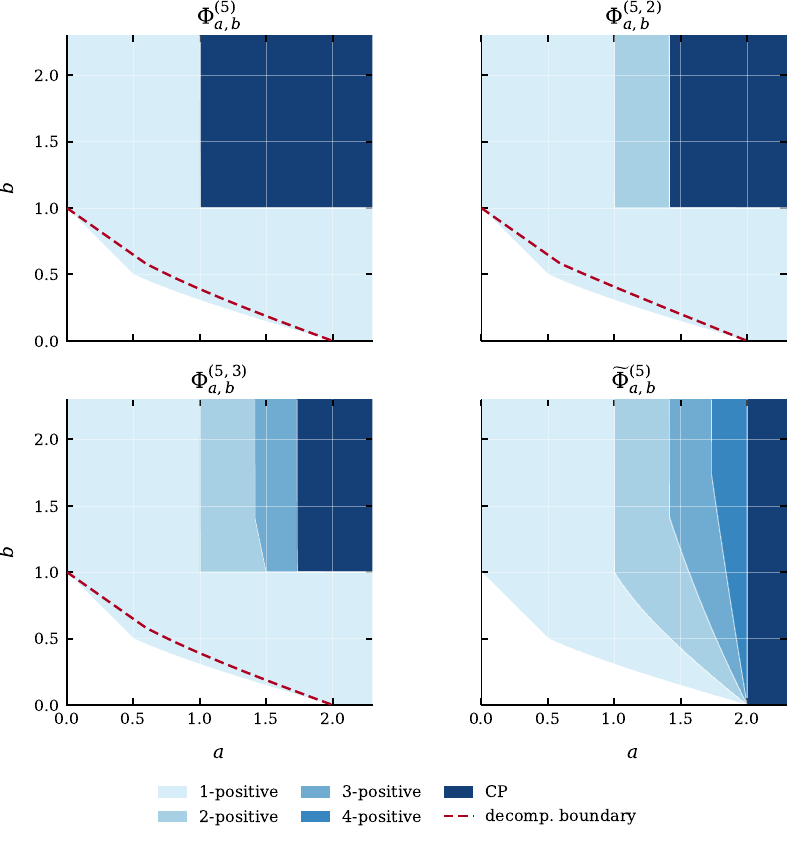}
\caption{Regions of $k$-positivity in the $(a,b)$-plane for the
  four families $\Phi_{a,b}^{(5)}$, $\Phi_{a,b}^{(5,2)}$,
  $\Phi_{a,b}^{(5,3)}$, and $\widetilde\Phi_{a,b}^{(5)}$. The
  color scale runs from light blue to dark blue: the lightest blue
  region is the positive, or $1$-positive, region, while
  progressively darker blue regions correspond to $2$-, $3$-, and
  $4$-positivity; the darkest blue region is the completely positive
  region. The dashed red curves indicate the decomposability boundary
  separating decomposable maps from indecomposable maps. For the
  star-shaped family $\widetilde\Phi_{a,b}^{(5)}$, the whole
  positivity region is decomposable, so no nontrivial dashed red
  boundary appears.}
\label{fig:Phi5}
\end{figure}

\subsection{Symmetry and comparison of the interpolating families}
\begin{remark}
Although the interpolating family was defined for $2\le r\le d-2$, the
formula for $F_{d,r,a}$ admits the formal specialization $r=1$.  Under this
specialization, its nonlinear branch coincides with the full-dimensional
detection condition for $\Phi_{a,b}^{(d)}$.  The universal linear branch is
supplied separately by the embedded qutrit detector in both settings.  For
$2\le r\le d-2$, the additional block $Q_J$ is the term that makes the
decomposable construction match the full interpolating PPT test on the
nonlinear branch.
\end{remark}

\begin{remark}[Symmetry on the interpolation parameter] For the interpolating family, the exact boundary is governed by 
\begin{equation}
    F_{d,r,a}(c) = a-\frac{n c^2}{a+(n-1)(1-c)} -\frac{r
    c^2}{a+(r-1)(1-c)}, \qquad n=d-r-1, \quad 1 \le r \le d-2
\end{equation}
Since $n+r=d-1$, the function $F_{d,r,a}$ is symmetric under $n\leftrightarrow r$. 
Consequently the decomposability boundary depends only on the
unordered pair $\{n,r\}$. In particular, 
\begin{equation}
    b_{\rm dec}^{(d,r)}(a) = b_{\rm dec}^{(d,d-1-r)}(a). 
\end{equation}
For example, in dimension $d=5$, the original Choi-type family $\Phi_{a,b}^{(5)}$, corresponding to $(n,r)=(3,1)$, has the same decomposability boundary as the
interpolating family $\Phi_{a,b}^{(5,3)}$, corresponding to
$(n,r)=(1,3)$. The middle case $\Phi_{a,b}^{(5,2)}$, where
$(n,r)=(2,2)$, gives a nearby but distinct curve. Thus the
boundary depends only mildly on the interpolation parameter, until the star-shaped endpoint is reached; at that endpoint the nondecomposable region disappears, because the whole positivity region of $\widetilde\Phi_{a,b}^{(d)}$ is decomposable. \end{remark}

The combined effect of the two endpoint patterns and the intermediate values
of $r$ is displayed for $d=5$ in Fig.~\ref{fig:Phi5}.

\begin{remark}
Every $k$-positive member of the interpolating family with $k\ge2$ is
decomposable.  Hence every indecomposable member is positive only at level
$k=1$.
\end{remark}

\section{Conclusion}
\label{sec:conclusion}
We have determined the positivity, higher-positivity, and decomposability
structure of two sparse two-parameter families of maps on $M_d$, together with
a family interpolating between their coupling patterns. All the results are summarized in Table~\ref{tab:summary-families}. The principal
families share the same positivity region, but their behavior beyond ordinary
positivity is opposite.  For the Choi-type maps $\Phi_{a,b}^{(d)}$,
$2$-positivity already implies complete positivity, whereas ordinary
positivity contains a nontrivial indecomposable sector.  The star-shaped maps
$\widetilde\Phi_{a,b}^{(d)}$, by contrast, retain a genuine hierarchy of
$k$-positive cones, yet every positive member is decomposable.

For $\Phi_{a,b}^{(d)}$ we obtained the exact decomposable/indecomposable
boundary in every dimension.  The proof combines an explicit
$P+Q^\Gamma$ decomposition above the boundary with two complementary PPT
certificates below it.  Embedded qutrit states detect the universal linear
branch, while a full-dimensional family detects the nonlinear branch.  The
full-dimensional states are PPT edge states for every $d\ge3$; in the qutrit
case they generate extremal and exposed rays of the PPT cone, whereas in
higher dimensions explicit PPT perturbations show that they are not extremal.
Both the detecting states and their partial transposes have Schmidt number
two.  The resulting duality argument proves that every indecomposable map in
the Choi-type family is atomic, so the atomic and indecomposable regions
coincide exactly.

The interpolating families separate the mechanisms responsible for these
phenomena.  Their higher-positivity hierarchy is inherited from an embedded
star-shaped block, while their exact decomposability boundary follows from a
refined decomposition containing an additional star-leaf block.  On the
nonlinear branch, the boundary depends only on the unordered pair formed by
the numbers of Choi-type and star-shaped legs.  This symmetry explains why
different interpolating patterns may have identical decomposability
thresholds even though their higher-positivity cones differ.

The examples developed here provide a controlled setting in which block
positivity, $k$-positivity, complete positivity, decomposability, atomicity,
Schmidt number, and PPT-cone geometry can all be compared analytically.
Natural extensions include less symmetric sparse coupling graphs, rectangular
matrix algebras, and constructions that support genuinely $k$-positive
indecomposable maps for $k\ge2$.

\begin{table*}[h]
\setcellgapes{3pt}
\makegapedcells

\begin{tabular}{>{\bfseries}l l l l}
\textbf{Property} &
\textbf{Choi-type $\bm{\Phi_{a,b}^{(d)}}$} &
\textbf{Star-shaped $\bm{\widetilde\Phi_{a,b}^{(d)}}$} &
\textbf{Interpolating $\bm{\Phi_{a,b}^{(d,r)}}$} \\
\hline

Positivity &
\makecell[tl]{Common region \\
              (Prop.~\ref{prop:common-positivity})} &
\makecell[tl]{Common region \\
              (Prop.~\ref{prop:common-positivity})} &
\makecell[tl]{Common region, \\
              independent of $r$ \\
              (Prop.~\ref{prop:Cabdr-positivity})} \\

$k$-positivity ($k\ge 2$) &
\makecell[tl]{Collapses to CP: $a\ge 1,\; b\ge 1$ \\
              (Prop.~\ref{thm:C-collapse})} &
\makecell[tl]{Strict hierarchy \\
              for $2\le k\le d-1$ \\
              (Props.~\ref{thm:tilde-general-k}, \ref{prop:tilde-endpoints})} &
\makecell[tl]{$b\ge 1$ and $\widetilde\Phi_{a,b}^{(r+1)}$ is $\ell$-pos \\
              with $\ell = \min\{k,r+1\}$ \\
              (Prop.~\ref{prop:Cabdr-kpos})} \\

Complete positivity (CP) &
\makecell[tl]{$a\ge 1,\; b\ge 1$ \\
              (Prop.~\ref{thm:C-collapse})} &
\makecell[tl]{$b\ge 0,\; a\ge\sqrt{d-1}$ \\
              (Prop.~\ref{prop:tilde-cp})} &
\makecell[tl]{$b\ge 1,\; a\ge\sqrt{r}$ \\
              (Prop.~\ref{prop:Cabdr-kpos})} \\

Indecomposability &
\makecell[tl]{Exact boundary $b\ge b_{\mathrm{dec}}^{(d)}(a)$, \\
              linear ($d=3$) or linear \\
              and cubic ($d\ge4$) (Props.~\ref{prop:C-decomp-exact-side}, \ref{prop:exact-decomp-boundary}). \\
              Atomic (Prop.~\ref{prop:exact-atomicity}).} &
\makecell[tl]{Decomposable on entire \\
              positivity region \\
              (Prop.~\ref{prop:tilde-decomp-full}).} &
\makecell[tl]{Exact boundary $b\ge b_{\mathrm{dec}}^{(d,r)}(a)$, \\
              linear and cubic \\ 
              (Props.~\ref{prop:Cabdr-improved-decomp}, \ref{prop:Cabdr-exact-decomp}).\\ Atomic on the linear branch (Rem.~\ref{rem:Cabdr-atomic-linear})} \\

\makecell[tl]{\textbf{Detector PPT states}} &
\makecell[tl]{Embedded qutrit $\widehat R_{x,y}^{(d;i_0)}$ (linear) \\
                Full-dim. $\rho_{x,y}^{(d)}$ (cubic) \\
                All edge states, $\mathrm{SN}=2$; \\
                Extremal/exposed iff $d=3$ \\
                (Props.~\ref{prop:ppt-detection-full-region}, \ref{prop:Phi-embedded-qutrit-test}, \ref{prop:Rxy-new-edge}--\ref{prop:Phi-embedded-qutrit-properties})} &
Not applicable &
\makecell[tl]{Embedded qutrit (linear) \\
              Full detection $R_{x,y}^{(d,r)}$ (cubic) \\
              (Props.~\ref{prop:Cabdr-embedded-qutrit-test}, \ref{prop:Cabdr-PPT-candidate})} \\
\end{tabular}
\caption{Summary of the structural properties of the Choi-type family
$\Phi_{a,b}^{(d)}$, the star-shaped family $\widetilde\Phi_{a,b}^{(d)}$,
and the interpolating family $\Phi_{a,b}^{(d,r)}$ (for $d\ge4$ and 
$2\le r\le d-2$).}

\label{tab:summary-families}

\end{table*}

\end{document}